\documentclass[11pt,a4paper]{article}
\usepackage[margin=22mm]{geometry}
\usepackage{amsmath,amssymb,amsthm,bm}
\usepackage{graphicx}
\usepackage{booktabs}
\usepackage[hidelinks]{hyperref}
\usepackage{xcolor}
\usepackage{microtype}
\usepackage{authblk}
\newtheorem{theorem}{Theorem}
\newtheorem{proposition}{Proposition}
\newtheorem{definition}{Definition}

\newcommand{\Z}{\mathbb{Z}}
\newcommand{\rps}{\mathsf{g}}

\title{\textbf{Rock--paper--scissors logic: chirality as a resource for physical computation}}
\author[1]{Young-Kyun Kwon\thanks{Corresponding author: \texttt{ykkwon@khu.ac.kr}}}
\affil[1]{Department of Physics and Research Institute for Basic Sciences, Kyung Hee University, Seoul 02447, Republic of Korea}
\date{\today}

\begin{document}
\maketitle

\begin{abstract}
Can symmetry breaking serve as a resource for physical computation? We investigate rock--paper--scissors (RPS) logic, a ternary logic based on non-transitive cyclic dominance, and its dynamical implementation using parametric oscillators. We show that commutative, conservative binary operations respecting cyclic-translation symmetry exist only for odd numbers of states and necessarily break reflection symmetry. Three states constitute the unique nontrivial cyclic alphabet for which a constant phase bias applied to an equal-weight phasor sum suffices to realize such an operation through nearest-state selection. Building on the functional completeness of tournament algebras, we determine exact minimum expression-tree sizes for basic ternary operations and show that programmable chirality reduces the sizes of maximum and minimum operations from fourteen to four gates without auxiliary phase shifts. Comparison with conventional phasor-majority logic quantifies the trade-off between gate count, injected signals, input weights and auxiliary phase shifts. A chiral period-tripling parametron implements RPS and its mirror counterpart through opposite coupling-phase biases. Analytical bifurcation and capture dynamics explain the clocked operation, while numerical simulations validate the gate in phase-reduced, amplitude--phase and time-domain models. The reduced models demonstrate signal restoration and robustness against phase noise and amplitude mismatch, with barrier-top first-passage dynamics quantitatively described by an exact Fokker--Planck analysis. Coupled 20-oscillator half-adder simulations in both phase-reduced and amplitude--phase models demonstrate physical composability and reveal how holding-pump control suppresses back-action-induced errors, even with reciprocal coupling. These results connect the symmetry of logical operations to the nonlinear dynamics of their implementation and establish a framework for chirality-programmable multivalued computing.
\end{abstract}

\section{Introduction}
Robust digital computation rests on the ability of a physical device to distinguish, regenerate and transmit discrete states. Binary logic does this with two voltage rails and a threshold, and conventional multi-valued logic (MVL)~\cite{post1921,miller2007} extends the same level encoding to $k$ ordered levels $0<1<\dots<k-1$ with $\min$ and $\max$ as primitives. Level encoding has two well-known costs for the intermediate levels: at a fixed supply their noise margins shrink, and, unlike the rails, in conventional level-encoded circuits they have no natural attractor---a CMOS stage regenerates its output at $V_{\rm DD}$ or ground through its own gain, whereas holding $V_{\rm DD}/2$ requires a reference and additional circuitry for restoration~\cite{miller2007}; together with fabrication, interconnect and ecosystem factors, these have kept MVL from displacing binary CMOS for six decades. More generally, physical computing architectures can exploit the intrinsic dynamics of their constituent devices, as demonstrated by stochastic p-bits for invertible logic~\cite{camsari2017} and oscillator-based approaches to computation~\cite{wang2019}. Oscillatory systems offer an alternative in which information is encoded in phase rather than amplitude. On a cyclic phase space all logical states can be dynamically equivalent, each sitting in its own pump-induced attractor, and the question this paper asks is whether the symmetry of such a state space can be used not only to encode and restore information but to determine the algebraic structure of the computation itself.

Here we ask what happens if the state set is \emph{not} ordered at all, but carries instead the cyclic dominance relation of rock--paper--scissors: paper beats rock, scissors beats paper, rock beats scissors. There is no largest element. This relation is non-transitive, and it appears throughout science---in the Condorcet paradox of social choice, in cyclic competition in ecology~\cite{kerr2002}, and in the three-species non-reciprocal phase transitions of active matter~\cite{fruchart2021}---and as an abstract binary operation it has long been studied in universal algebra as the three-element cyclic \emph{tournament algebra}, whose functional completeness with constants follows from a general theorem on simple tournaments~\cite{palfy2007,kearnes2009}. Our focus is not the algebraic completeness of cyclic tournaments, which is known, but the physical consequences of their symmetry: how to synthesize circuits from the operation, what signal restoration it admits, which symmetry a physical system must break to perform it, how its handedness can be programmed, and how the resulting gates compose into restoring oscillator networks. Here we bring these questions together in a physical framework that connects cyclic tournament operations, symmetry-controlled phase locking, and the dynamics of composable logic networks. The symmetry answer is the central one: the effective input--output protocol must break reflection symmetry, i.e.\ the implementation must be \emph{chiral}, whether the chirality resides in a coupling phase, in an asymmetric use of delay lines, or in the readout.

Three-phase oscillators themselves are not new as ternary elements. Parametric circuits with three states were patented in the parametron era~\cite{onyshkevych1962}; Soma and Soma proposed a parametron-like element locked to the third subharmonic, whose operation is a majority vote on the phasor sum of its inputs, with cyclic negation supplied by $2\pi/3$ and $4\pi/3$ delay lines, and showed that majority, the two delays and constant signals suffice to build multiplexers, flip-flops and counters~\cite{soma2009}; and networks of period-tripling oscillators with symmetric couplings have been studied as three-state Potts machines for graph colouring, in optics~\cite{honari2020,kalinin2018}, in CMOS~\cite{gonul2024}, and in the quantum regime~\cite{lorch2019}. Phase-encoded \emph{binary} logic built on injection-locked self-sustaining oscillators (PHLOGON) has likewise established that phase encoding with pump-induced multistability gives restoration and noise immunity~\cite{wang2014,roychowdhury2015}. What all of the three-phase schemes share is a reflection-symmetric coupling: they are majority or energy-minimizing elements. We show below that this is precisely what prevents the reflection-symmetric majority primitive itself from realizing a non-transitive gate, and that a single additional ingredient---a chiral phase shift in the coupling, or equivalently an asymmetric use of the delay lines (Sec.~\ref{sec:circuits})---converts a three-phase majority element into an RPS gate. Restoration is thus inherited from phase encoding; what RPS adds is deterministic two-input winner selection by reflection breaking.

\section{The rock--paper--scissors gate}\label{sec:gate}
\begin{definition}[RPS gate]
Let $\Z_3=\{0,1,2\}$ label rock, paper and scissors, in the customary order, with the dominance relation $x+1\succ x \pmod 3$ ($x+1$ beats $x$): paper beats rock, scissors beats paper, and rock beats scissors. For a nonempty multiset of inputs with support $A\subseteq\Z_3$, a symbol $x\in A$ \emph{wins} if its predator $x+1\notin A$. The $n$-input RPS gate returns the unique winner when one exists; if $A=\Z_3$ there is no winner and the output is \emph{undecided}.
\end{definition}
For $n=2$ the gate is total: $\rps(x,x)=x$, $\rps(x,x+1)=\rps(x+1,x)=x+1$. Its truth table is given in Table~\ref{tab:truth}. Note that the gate depends only on the \emph{support} of the input multiset, not on multiplicities; a 1000-paper, 1-scissors input is won by scissors. We call this the \emph{set-RPS} gate. In Sec.~\ref{sec:device} we will meet its weighted (majority-like) relative, which arises naturally in oscillator implementations.

\begin{table}[htb]\centering
\caption{Truth table of the two-input RPS gate $\rps(x,y)$ ($0$=rock, $1$=paper, $2$=scissors).}
\label{tab:truth}
\begin{tabular}{c|ccc}
\toprule
$x\backslash y$ & 0 & 1 & 2\\
\midrule
0 & 0 & 1 & 0\\
1 & 1 & 1 & 2\\
2 & 0 & 2 & 2\\
\bottomrule
\end{tabular}
\end{table}

\subsection{The gate alone is not universal}
\begin{theorem}[$\Z_3$ equivariance]\label{thm:equiv}
Let $\sigma:x\mapsto x+1$ be the cyclic shift. Every function in the clone generated by $\rps$ and the projections is $\sigma$-equivariant, $f(\sigma x_1,\dots,\sigma x_n)=\sigma f(x_1,\dots,x_n)$, and idempotent, $f(x,\dots,x)=x$. In particular no constant function is generated, and $\rps$ alone is not functionally complete. Over two variables the clone contains exactly three functions, $\{x,\,y,\,\rps(x,y)\}$.
\end{theorem}
\begin{proof}
The dominance relation is invariant under $\sigma$, so $\rps(\sigma x,\sigma y)=\sigma\rps(x,y)$; equivariance and idempotence are preserved under composition and hold for projections. A constant function is not equivariant. For the last statement, $\rps$ is symmetric, and $\rps(x,\rps(x,y))=\rps(x,y)$ since $\rps(x,y)\in\{x,y\}$; exhaustive closure (Sec.~\ref{sec:methods}) confirms that no further function appears.
\end{proof}
This is analogous to the non-universality of XOR in Boolean logic, where the obstruction is affineness; here it is $\Z_3$-equivariance.

\subsection{With constants it is universal}
\begin{theorem}[Functional completeness]\label{thm:complete}
The RPS gate together with the three constants $0,1,2$ generates every ternary function. Explicitly, with $\rps$ written as $\rps(\cdot,\cdot)$,
\begin{align}
x+1 &= \rps\big(\rps(x,0),\,\rps(1,\rps(x,2))\big), \label{eq:succ1}\\
x+2 &= \rps\Big(\rps\big(1,\rps(2,\rps(x,0))\big),\;\rps\big(2,\rps(0,\rps(1,\rps(x,2)))\big)\Big), \label{eq:succ2}
\end{align}
(four and eight gates, the exact minima), and $\max(x,y)$ is obtained with 14 gates, also the exact minimum over expression trees (Appendix~\ref{app:expr}). Since $\{\max,\,x+1\}$ is a complete basis of three-valued logic (Post~\cite{post1921}), the claim follows. Exhaustive closure confirms that all $3^{9}=19{,}683$ two-input functions are generated, the last of them at depth~7.
\end{theorem}
Completeness itself is not new: the three-element cyclic tournament is a simple tournament, and P\'alfy and Kearnes proved that every simple tournament with more than two elements is functionally complete~\cite{palfy2007,kearnes2009}. Theorem~\ref{thm:complete} is the constructive version, with explicit expressions, exact closure depths and exact minimum tree sizes (Sec.~\ref{sec:circuits}), which is what a circuit designer needs. Two remarks. First, all three constants are necessary when only $\rps$ is available, because $\rps$ is \emph{conservative}, $\rps(x,y)\in\{x,y\}$, so a missing symbol can never be produced from the other two; once a cyclic shift is available (Sec.~\ref{sec:circuits}) one reference suffices. Second, unlike NAND, the gate is therefore complete only together with reference states; in a physical device these are reference signals, as $V_{\rm DD}$ and ground are in CMOS.

\begin{proposition}[Uniqueness]\label{prop:unique}
Let $q\ge2$ and let $f:\Z_q^2\to\Z_q$ be commutative, conservative ($f(x,y)\in\{x,y\}$) and $\Z_q$-equivariant ($f(x+1,y+1)=f(x,y)+1$). For even $q$ no such $f$ exists. For odd $q$ there are exactly $2^{(q-1)/2}$, one for each choice of dominance direction on the $(q-1)/2$ pairwise separations; for $q=3$ these are the RPS gate $\rps$ and its mirror image $\bar\rps(x,y)=-\rps(-x,-y)$, in which $x$ beats $x+1$.
\end{proposition}
\begin{proof}
Equivariance reduces $f$ to the values $f(0,d)$, $d\neq0$, and conservativity makes each a binary choice. Commutativity with equivariance gives $f(0,d)=f(d,0)=f(0,-d)+d$, which pairs the separation $d$ with $-d$: choosing $f(0,d)=d$ forces $f(0,-d)=0$ and vice versa. For even $q$ the antipodal separation $d=q/2$ is paired with itself, $f(0,q/2)=f(0,q/2)+q/2$, a contradiction. For odd $q$ the $(q-1)/2$ pairs are independent.
\end{proof}
RPS is therefore not one game rule among many: it is, up to reflection, the only deterministic, symmetric, conservative binary operation that respects the cyclic symmetry of three states, and the first case of a family of \emph{cyclic tournament logics} on odd $q$ (two for $q=3$, four for $q=5$, eight for $q=7$); as directed graphs these are the circulant (rotational) tournaments of graph theory~\cite{moon1968}, and what is new here is not their classification but their use as logic operations and the physical consequences of their symmetry. The mirror pair $(\rps,\bar\rps)$ will reappear as the two signs of a single physical parameter.

\subsection{Implementation requires chirality}
We now encode the three states as phases $\theta_x = 2\pi x/3$ on a circle and ask which symmetries an implementing dynamical system may have. The cyclic shift $\sigma$ acts as a rotation by $120^\circ$; a mirror $\mu:\theta\mapsto-\theta$ acts as $x\mapsto -x$, which fixes $0$ and swaps $1\leftrightarrow 2$. Rotations and mirrors generate the dihedral group $D_3\cong C_{3v}$.

\begin{theorem}[Chirality]\label{thm:chiral}
Let $q\ge3$ be odd and let $f$ be any of the cyclic tournament gates of Proposition~\ref{prop:unique}. Its reflection $f^\mu(x,y):=-f(-x,-y)$ is again such a gate, and for all distinct inputs $f^\mu(x,y)=x+y-f(x,y)$: reflection returns \emph{the other} input, i.e.\ it reverses every dominance direction. Consequently no $f$ is reflection-invariant, the $2^{(q-1)/2}$ gates form $2^{(q-3)/2}$ mirror pairs, and no dynamical system whose input--output map is equivariant under the dihedral group $D_q$ acting on the phase-encoded states can implement any of them. For $q=3$: an RPS implementation must break the mirror symmetry of the state space; the symmetry group of its logical input--output map is $C_3$, not $C_{3v}$.
\end{theorem}
\begin{proof}
Let $d=y-x\neq0$. Equivariance gives $f(x,y)=x+f(0,d)$ and $f(-x,-y)=-x+f(0,-d)$, and the proof of Proposition~\ref{prop:unique} shows that $f(0,d)=d$ exactly when $f(0,-d)=0$. If $f(0,d)=d$ then $f(x,y)=y$ and $f^\mu(x,y)=x-f(0,-d)=x$; if $f(0,d)=0$ then $f(x,y)=x$ and $f^\mu(x,y)=x-f(0,-d)=x+d=y$. In both cases $f^\mu(x,y)=x+y-f(x,y)\neq f(x,y)$. A $D_q$-equivariant map satisfies $f(\mu x,\mu y)=\mu f(x,y)$, i.e.\ $f=f^\mu$, which is impossible. For $q=3$ explicitly: $f(0,1)=\rps(0,1)=1$ would force $f(0,2)=f(\mu0,\mu1)=\mu1=2$, but $\rps(0,2)=0$. The same conclusion follows from the reflection $\rho_{x,y}(z)=x+y-z$ that exchanges two distinct inputs: a commutative and reflection-equivariant $f$ would satisfy $f(x,y)=f(\rho x,\rho y)=\rho f(x,y)$, but $\rho$ fixes neither of the two admissible outputs $x$ and $y$.
\end{proof}
The theorem has a direct physical reading, and it is important to state it precisely. What it constrains is the equivariance of the \emph{input--output map} under reflection, $\theta\to-\theta$; it says nothing about the symmetry of the physical system in other variables, and the obstruction is neither reciprocity nor time reversal. A system of oscillators coupled through an even potential of phase differences, $V=-J\sum\cos(\theta_i-\theta_j)$, is invariant under $\theta\to-\theta$, and if its initialization and readout are reflection-symmetric as well, its input--output map is $D_3$-equivariant and it cannot select a winner. Concretely, inputs at $0^\circ$ and $120^\circ$ act on an output oscillator through a resultant at $60^\circ$, exactly on the separatrix between two wells of the $\cos3\theta$ potential. The symmetric fixed point there is unstable for $K<3\Gamma$ (Sec.~\ref{sec:device}), so the system does not stay undecided: a fluctuation picks one well at random. What symmetry forbids is \emph{deterministic} selection of the cyclic winner. The reflection can be broken in several physically distinct ways: (a)~by a phase-shifted (Sakaguchi--Kuramoto) coupling $\sin(\theta_i-\theta+\alpha)$ from the inputs to the output, the route taken below; the coupling is unidirectional when, as in the clocked gate, the inputs are clamped and receive no back-action. In a bidirectional Sakaguchi--Kuramoto bond the \emph{same} lag $\alpha$ in both directions gives torques $K\sin(\Delta+\alpha)$ and $K\sin(-\Delta+\alpha)$ whose sum $2K\sin\alpha\cos\Delta$ does not vanish, so the dynamics is not derivable from a potential, whereas \emph{opposite} lags on the two directed links, $K\sin(\Delta+\alpha)$ and $-K\sin(\Delta+\alpha)$, are exactly the gradient of a bond potential, case~(b); (b)~by an \emph{equilibrium} chiral interaction on an oriented bond, $V_{ij}=-J\cos(\theta_i-\theta_j-\alpha)$, the XY analogue of a Dzyaloshinskii--Moriya interaction, which derives from a bond potential (this does not by itself make the clocked device an equilibrium system) and breaks reflection symmetry, which maps $\alpha\to-\alpha$; in a spin realization such an interaction can be even under microscopic time reversal; (c)~by an explicitly time-reversal-breaking element. In Sec.~\ref{sec:network} we simulate both (a) and (b) in a full network; (b) works, but only when the back-action it exerts on finished stages is dominated by the holding pump. For fixed (clamped) inputs the output dynamics of Eq.~\eqref{eq:phase} is itself a gradient flow of $V(\theta)=-(\Gamma/3)\cos3\theta-K\sum_iw_i\cos(\theta-\theta_i-\alpha)$, which shows that a potential can carry the required chirality; what is non-equilibrium in the gate is the clamping of the inputs and the pump, not the coupling. Mechanism~(a) is the one shared with cyclic dominance in population dynamics and in active matter, where it arises from non-reciprocal interactions away from equilibrium~\cite{fruchart2021}.

The theorem also explains why the existing three-phase oscillator schemes stop at majority. The phasor-sum majority of Ref.~\cite{soma2009} and the dissipatively coupled Potts networks of Refs.~\cite{honari2020,gonul2024,lorch2019} are all $D_3$-equivariant; for two distinct inputs they are undecided by symmetry, and a decision appears only when a third input breaks the tie. Soma and Soma state this explicitly: their majority is \emph{undefined} whenever the phasor sum falls on a separatrix between two basins, ``the oscillation becomes unstable and such situation needs to be avoided''~\cite{soma2009}. The two-input case $(0^\circ,120^\circ)$ is exactly that situation. What we add is the observation that the resultant can be rotated relative to the fixed separatrices: a chiral phase shift $\alpha$ in the coupling moves it off the mirror line and into the basin of the predator, so that the forbidden input becomes the decided one. Breaking the mirror is therefore not a detail of our implementation but the content of the gate. We note that mirror symmetry can be broken without breaking time reversal. In a single three-photon Kerr parametric oscillator the tunnelling amplitudes between the three phase-space wells carry a gauge-invariant loop phase, and Vijaywargia \emph{et al.}\ have shown that it drives a perfectly chiral circulation $0\to2\to1\to0$ (or its reverse, selectable by the drive detuning) even though the Hamiltonian is real in the Fock basis~\cite{vijaywargia2026}. Such a system is $C_3$- but not $C_{3v}$-symmetric and is admissible under Theorem~\ref{thm:chiral}; the phase-shifted coupling used below is the classical, dissipative route to the same symmetry class.

\section{A chiral period-tripling parametron}\label{sec:device}
\begin{figure}[tb]\centering
\includegraphics[width=0.72\textwidth]{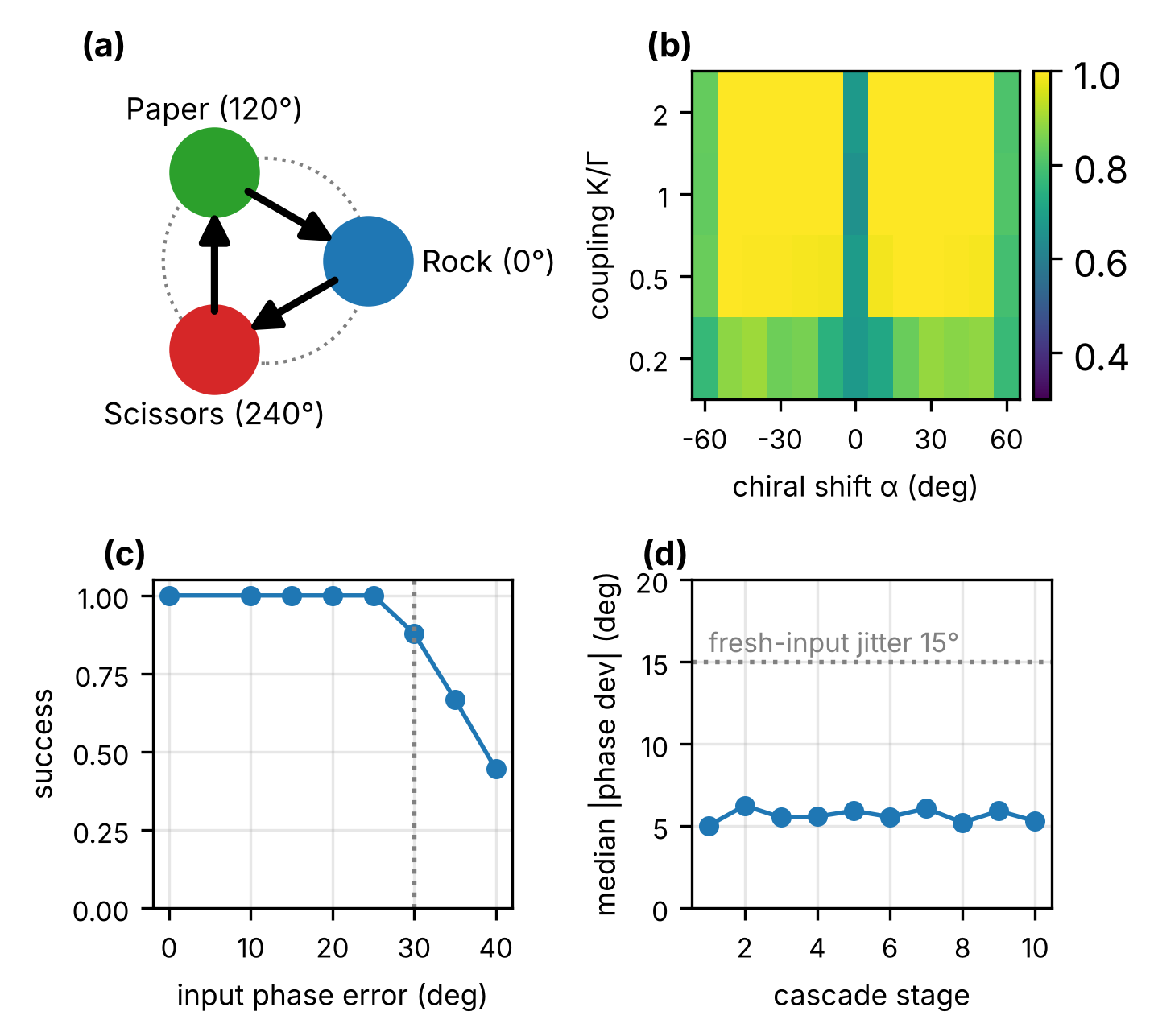}
\caption{\textbf{The chiral period-tripling parametron gate.} (a)~Cyclic dominance (arrow: beats) and phase encoding. Panels (b)--(d) integrate the phase-reduced model, Eq.~\eqref{eq:phase}, with the clock protocol of Sec.~\ref{sec:methods}. (b)~Truth-table success over $(K/\Gamma,\alpha)$, evaluated against $\rps$ for $\alpha>0$ and against the mirror gate $\bar\rps$ for $\alpha<0$; at $\alpha=0$ (mirror-symmetric) the three equal-input entries are still correct but the six distinct-input entries are decided at random, so the mean success drops to $\sim2/3$, while $10^\circ\le\alpha\le50^\circ$ gives $100\%$ within the sampled grid and trials for $K/\Gamma\ge0.5$; the drop at small $K/\Gamma$ is the capture threshold of Eq.~\eqref{eq:capture}. (c)~Success versus common-mode input phase error at $\alpha=30^\circ$, confirming the analytic margin of Eq.~\eqref{eq:margin}. (d)~Median output phase deviation along a 10-stage cascade with $\pm15^\circ$ jitter added to every fresh input ($D/\Gamma=0.05$): the deviation is restored at every stage to the noise floor, whose median is predicted by the Ornstein--Uhlenbeck estimate $0.674\sqrt{D/3\Gamma}=5.0^\circ$.}
\label{fig:gate}
\end{figure}

The two requirements---three restorable states, and chirality---are met by a single device (Fig.~\ref{fig:gate}). An oscillator of natural frequency $\omega$ driven parametrically at $3\omega$ undergoes, for suitable pump strength and detuning, period tripling and locks to one of three phases $\theta\in\{0,120^\circ,240^\circ\}$~\cite{zhang2017,svensson2017,honari2020,lorch2019}, the three-state analogue of the period-doubling parametron~\cite{goto1959,soma2009}; this provides the three states and, crucially, \emph{restoration}: a slightly perturbed phase relaxes back to the nearest well. Signals from input oscillators are injected through a coupling carrying a fixed phase shift $\alpha$, as in the Sakaguchi--Kuramoto model~\cite{sakaguchi1986}; with the sign convention below, $\alpha>0$ advances the injected resultant in the direction of the predator. In the phase-reduced (slow) description,
\begin{equation}
\begin{aligned}
\dot\theta &= -\Gamma\sin3\theta + K\sum_i w_i\sin(\theta_i-\theta+\alpha) + \xi(t),\\
\langle\xi(t)\xi(t')\rangle &= 2D\,\delta(t-t'),
\end{aligned}
\label{eq:phase}
\end{equation}
where $\Gamma$ is the pump-induced restoring strength and $K$ the injection strength.

\paragraph{Decision rule.}
With two inputs at $a$ and $a+120^\circ$, the injected resultant points at $a+60^\circ+\alpha$. For $0<\alpha<60^\circ$ it lies in the basin of $a+120^\circ$, i.e.\ of $a+1$, which is precisely the winner: $a+1$ beats $a$. With inputs $a$ and $a-120^\circ$ the resultant is at $a-60^\circ+\alpha$, in the basin of $a$, again the winner ($a$ beats $a-1$). Equal inputs $(a,a)$ give a resultant at $a+\alpha$, in the basin of $a$ for any $|\alpha|<60^\circ$, including $\alpha=0$; chirality is needed only for distinct inputs. Three distinct inputs of equal weight sum to zero and the output is chosen by noise (or, if the relaxation step preserves the previous phase, held)---the \emph{undecided} outcome; note that neither a random nor a held output signals ``undecided'' by itself, so a circuit that must detect it needs a validity flag, e.g.\ a detector of the vanishing resultant amplitude. Thus Eq.~\eqref{eq:phase} with $0<\alpha<60^\circ$ realizes Table~\ref{tab:truth}, under the clocking and capture conditions made precise below.

The phasor argument is a statement about where the resultant points; that the output actually arrives there follows from two facts about $F(\theta)=-\Gamma\sin3\theta+KR\sin(\psi-\theta)$, where $Re^{i\phi}=\sum_iw_ie^{i\theta_i}$ and $\psi=\phi+\alpha$. (i)~\emph{Basin invariance} (noiseless): at the boundaries $\theta_k\pm60^\circ$ of the basin $I_k$ containing $\psi$ the pump term vanishes and $F(\theta_k-60^\circ)>0$, $F(\theta_k+60^\circ)<0$ for $KR>0$, so the vector field points into $I_k$ at both ends; a state that has entered the selected basin during the input hold cannot leave it during the pump ramp, and after input release the pure pump dynamics preserves every basin. With noise the boundary can be crossed by activation; after input release, when the potential is stationary, this happens at the rate computed in Sec.~\ref{sec:numerics}, while during the ramp the barrier is time-dependent and no stationary rate applies. (ii)~\emph{Instability of the symmetric point}: at $\alpha=0$ with inputs $0^\circ$ and $120^\circ$ ($R=1$, $\psi=60^\circ$) the fixed point $\theta^*=60^\circ$ has $F'(\theta^*)=3\Gamma-K$, unstable for $K<3\Gamma$; the mirror-symmetric gate therefore does not hang but decides at random, which is what Fig.~\ref{fig:gate}(b) shows at $\alpha=0$.

\begin{figure}[tb]\centering
\includegraphics[width=\textwidth]{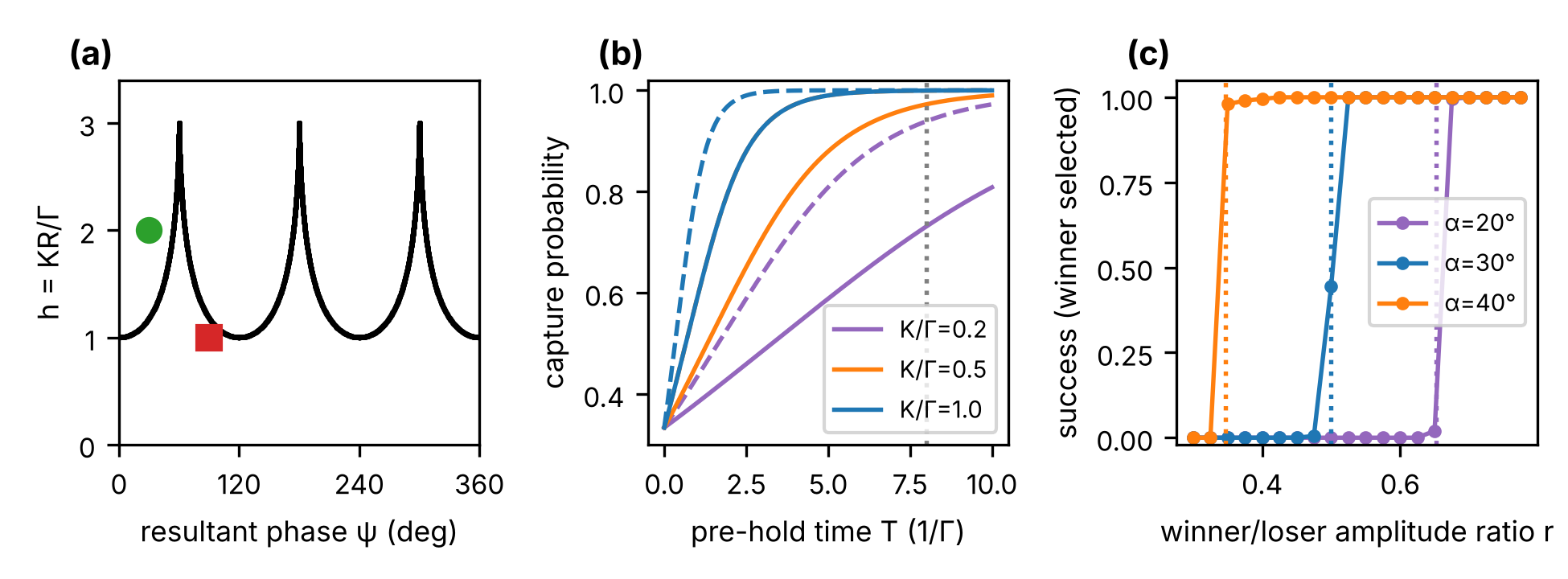}
\caption{\textbf{Operating points, capture and amplitude mismatch (phase model).} (a)~Saddle-node locus $h_{\rm SN}(\psi)$ of the locked gate at $\alpha=30^\circ$: above it the output has one attractor, below the lowest branch three. Equal inputs (circle, $h=2$) are above it, distinct inputs (square, $h=1$) below it. (b)~Capture probability of Eq.~\eqref{eq:capture} versus pre-hold time for distinct (solid) and equal (dashed) inputs; the dotted line is the pre-hold used in all simulations. (c)~Success versus winner/loser amplitude ratio $r$ for distinct inputs at three values of $\alpha$ (200 trials per point); dotted lines are the thresholds of Eq.~\eqref{eq:ampl}.}
\label{fig:dyn}
\end{figure}

\paragraph{Operating points and capture.}
The locked gate, $F(\theta)=0$, has one or three attractors depending on $h=KR/\Gamma$ and $\psi$. Setting $F=F'=0$ gives the saddle-node locus in closed form, $h_{\rm SN}e^{i\psi}=e^{i\theta^*}(-3\cos3\theta^*+i\sin3\theta^*)$, i.e.\ $h_{\rm SN}=\sqrt{1+8\cos^23\theta^*}$, which runs from $h=1$ when $\psi$ points at a well to $h=3$ when it points at a separatrix, where the bifurcation is degenerate by symmetry [Fig.~\ref{fig:dyn}(a)]. At the design point $K=\Gamma$, $\alpha=30^\circ$ the two kinds of truth-table entry sit on opposite sides of this locus: equal inputs ($R=2$, $h=2$, $\psi=a+\alpha$) have a single attractor, so the output is selected irrespective of its initial phase, whereas distinct inputs ($R=1$, $h=1$, $\psi=a+60^\circ+\alpha$) lie below the locus ($h_{\rm SN}=1.18$ at that $\psi$) and retain three attractors. For distinct inputs the gate therefore relies on the clock: during the pre-hold, with the pump off, the output obeys $\dot\theta=KR\sin(\psi-\theta)$, whose exact solution $\tan[(\theta-\psi)/2]=\tan[(\theta_0-\psi)/2]\,e^{-KRt}$ gives the probability that a uniformly random initial phase has been drawn into the arc $(\psi+\ell,\psi+u)$ after a pre-hold $T$,
\begin{equation}
\begin{aligned}
P_{\rm cap}(T)=\frac1\pi\Big[&\arctan\!\big(e^{KRT}\tan\tfrac u2\big)\\
&-\arctan\!\big(e^{KRT}\tan\tfrac \ell2\big)\Big],
\end{aligned}
\label{eq:capture}
\end{equation}
with $(\ell,u)=(-30^\circ,90^\circ)$ for the winner's basin at $\alpha=30^\circ$ and distinct inputs, and $(-90^\circ,30^\circ)$ for equal inputs. Basin invariance then makes $P_{\rm cap}$ a lower bound on the noiseless success probability (the inputs keep pulling during the ramp). With $T=8/\Gamma$ it gives $99.95\%$ (distinct) and $>99.99\%$ (equal) at $K/\Gamma=1$, $97.2\%$ and $99.95\%$ at $K/\Gamma=0.5$, and $73\%$ and $94\%$ at $K/\Gamma=0.2$, against measured $100\%$, $99.7\%$/$100\%$ and $81\%$/$98\%$ [Fig.~\ref{fig:dyn}(b)]: the $K/\Gamma$ threshold in Fig.~\ref{fig:gate}(b) is a capture-time threshold, $KRT\gtrsim4$, not a locking threshold, and it can be moved by lengthening the pre-hold.

\paragraph{Noise margin.}
Let both inputs carry a common phase error $\delta$. The tie case $(a,a)$ places the resultant at $a+\alpha+\delta$, which must stay within $\pm60^\circ$ of $a$: $-60^\circ-\alpha<\delta<60^\circ-\alpha$. The non-tie cases require $\delta>-\alpha$ (resultant at $a+60^\circ+\alpha+\delta$ must stay above $a+60^\circ$). The margin against errors of either sign is therefore
\begin{equation}
\Delta\theta_{\rm margin}=\min(\alpha,\;60^\circ-\alpha),
\label{eq:margin}
\end{equation}
in the ideal phasor-selection limit (equal input amplitudes, instantaneous selection), maximized at $\alpha=30^\circ$ where it equals $30^\circ$---one quarter of the $120^\circ$ state spacing, and identical for all three states: on the circle no state is ``in the middle,'' and every state sits at the bottom of a pump-induced well, so each is both two-sidedly protected and actively restored, whereas comparable restoration of the intermediate level in level-encoded MVL generally requires additional circuit elements. Amplitude mismatch is tolerated in the same limit: with the winner's amplitude reduced to a fraction $r$ of the loser's, the resultant of inputs $0^\circ$ and $120^\circ$ still enters the winner's basin provided
\begin{equation}
r>\frac{\sin(60^\circ-\alpha)}{\sin(60^\circ+\alpha)},
\label{eq:ampl}
\end{equation}
i.e.\ $r>1/2$ at $\alpha=30^\circ$; with an additional phase error $\pm\delta$ on each input the bound tightens to $r>\sin(30^\circ+\delta)/\cos\delta$ ($0.65$ at $\delta=10^\circ$, $0.82$ at $20^\circ$). The gate is thus a rotation of the resultant, not a comparison of amplitudes, and it degrades gracefully. Equation~\eqref{eq:ampl} is the ideal resultant-selection threshold; in the clocked phase model the simulated success versus $r$ switches from $0$ to $1$ within one grid step ($0.025$) of the predicted thresholds $0.653$, $0.500$ and $0.347$ at $\alpha=20^\circ$, $30^\circ$ and $40^\circ$ [Fig.~\ref{fig:dyn}(c)].

\paragraph{Clocking.}
As with the historical parametron~\cite{goto1959}, the gate is clocked: inputs are applied, the pump is ramped on so that the output locks in the basin selected by the inputs, the inputs are released, and the output relaxes to the well bottom. A three-phase pump clock then provides directed logical signal propagation through a chain, even when the couplings themselves are reciprocal (Sec.~\ref{sec:network}). In our simulations, omitting the pre-hold or the release step reduced the truth-table success from $100\%$ to $40$--$60\%$: the clock protocol is part of the gate.

\paragraph{Weighted RPS.}
Because the injection is a vector sum, Eq.~\eqref{eq:phase} implements a \emph{weighted} (majority-like) RPS: $3\times$paper $+1\times$scissors gives paper, and $2\times$scissors$+2\times$paper$+1\times$rock gives scissors. The set-RPS of Definition~1 is recovered either in the two-input limit or by saturating each symbol's presence in a one-hot pre-stage. We regard the weighted gate, a \emph{chiral $\Z_3$ majority gate}, as the natural hardware primitive. The three operations---binary RPS, set-RPS and weighted RPS---must be kept distinct: binary RPS is total and commutative but not associative ($\rps(\rps(0,1),2)=2$ whereas $\rps(0,\rps(1,2))=0$), so a tree of binary gates fed three distinct symbols returns a grouping-dependent value where set-RPS returns \emph{undecided}, and the one-hot pre-stage that recovers set-RPS from the weighted gate is additional circuitry that must be charged to depth and cost.

\paragraph{Programmable chirality.}
The sign of $\alpha$ is the physical parameter that selects between the two operations of Proposition~\ref{prop:unique}: for $0<\alpha<60^\circ$ the device computes $\rps$ ($x+1$ beats $x$), for $-60^\circ<\alpha<0$ its mirror image $\bar\rps$ ($x$ beats $x+1$), and at $\alpha=0$ it decides distinct inputs at random. A gate whose coupling phase can be set, or two gate types on one chip, therefore gives both chiralities for the price of a second coupling-phase setting rather than of additional gates, and this is not a curiosity: with $\{\rps,\bar\rps\}$ and constants, $\max(x,y)=\rps(\bar\rps(x,y),\bar\rps(2,\rps(x,y)))$ and $\min(x,y)=\bar\rps(\rps(x,y),\rps(0,\bar\rps(x,y)))$ need 4 gates each instead of 14, $x+2$ needs 4 instead of 8, $-x$ 4 instead of 6, the half-adder carry 3 instead of 6, and the closure depth drops from 7 to 5 (Sec.~\ref{sec:circuits}).

\section{Numerical verification}\label{sec:numerics}
\paragraph{Phase-reduced model.}
Figure~\ref{fig:gate}(b--d) summarizes Eq.~\eqref{eq:phase} integrated with the clock protocol above (Sec.~\ref{sec:methods}). At $K/\Gamma=1$, $\alpha=30^\circ$ all nine truth-table entries are reproduced in $100\%$ of trials from random initial phases; the $\alpha$ window is $10^\circ$--$50^\circ$ and the $K/\Gamma$ threshold is $\sim0.5$. Common-mode input errors up to $25^\circ$ and differential errors up to $20^\circ$ are tolerated, in agreement with Eq.~\eqref{eq:margin}. Phase noise of $D/\Gamma=0.1$ leaves the success at approximately $99\%$ ($D$ is an effective phase-noise strength; no fluctuation--dissipation relation is implied). With three distinct inputs the output is uniformly distributed over the three states (104/89/107 in 300 trials).

\emph{Noise floor and retention.} After input release the output sits in a well of $V(\theta)=-(\Gamma/3)\cos3\theta$; linearizing, $\dot{\delta\theta}=-3\Gamma\,\delta\theta+\xi$ is an Ornstein--Uhlenbeck process with $\langle\delta\theta^2\rangle=D/3\Gamma$, i.e.\ $\sigma_\theta=7.4^\circ$ and median $|\delta\theta|=0.674\,\sigma_\theta=5.0^\circ$ at $D/\Gamma=0.05$, in agreement with the $5^\circ$ median observed in the cascade (Fig.~\ref{fig:gate}e). The barrier between wells is $\Delta V=2\Gamma/3$. After input release the potential is stationary and the mean first-passage time from the well bottom to a barrier top is given exactly by the backward Fokker--Planck integral $\tau_{\rm FP}=D^{-1}\int_0^{\pi/3}dy\,e^{V(y)/D}\int_0^{y}dz\,e^{-V(z)/D}$, which in the weak-noise limit reduces to $1/4k$ with the Kramers rate $k\simeq(3\Gamma/2\pi)\exp(-2\Gamma/3D)$ per neighbouring well (a trajectory at the top returns with probability one half, so the retention time of a stored symbol is $\tau\simeq2\tau_{\rm FP}\simeq1/2k$). The retention time itself, the mean first-passage time to an adjacent well bottom (the classical counterpart of the fluctuation-induced switching between period-tripling states analysed in Ref.~\cite{zhang2019}), has the closed form $\tau_{\rm ret}=(2\pi^2/9D)\,I_0^2(\Gamma/3D)$ with $I_0$ the modified Bessel function, which reduces to $(\pi/3\Gamma)\exp(2\Gamma/3D)=1/2k$ for $D\ll\Gamma$; it gives $6.7\times10^5$, $903$, $305$, $104$ and $36.5\,\Gamma^{-1}$ at $D/\Gamma=0.05$, $0.10$, $0.12$, $0.15$ and $0.20$, against $2\tau_{\rm FP}=6.7\times10^5$, $901$, $302$, $102$ and $34.4\,\Gamma^{-1}$. At $D/\Gamma=0.05$ the exact integral gives $\tau_{\rm FP}=3.4\times10^{5}\,\Gamma^{-1}$, i.e.\ a retention time of $6.7\times10^{5}\,\Gamma^{-1}$ ($6.5\times10^5$ from Kramers): the pump stabilizes the stored symbol with a finite mean retention time that grows exponentially with the pump strength. Where first passage can be sampled directly, $D/\Gamma=0.10$--$0.20$ ($\Delta V/D=3.3$--$6.7$), Euler--Maruyama simulations with $dt=0.0025$ give $\tau_{\rm FP}=468\pm8$, $160\pm3$, $56.3\pm0.9$ and $18.4\pm0.3\,\Gamma^{-1}$ at $D/\Gamma=0.10$, $0.12$, $0.15$ and $0.20$ (4000 trajectories each, none censored), against the exact $450$, $151$, $51.0$ and $17.2\,\Gamma^{-1}$ and the Kramers values $411$, $135$, $44.6$ and $14.7\,\Gamma^{-1}$. The Kramers formula is thus $9$--$15\%$ below the exact result in the simulated range ($4\%$ at $D/\Gamma=0.05$), and the simulations lie a further $4$--$10\%$ above it; this residual decreases with the time step (at $D/\Gamma=0.2$: $19.1$, $18.4$, $17.4\pm0.3\,\Gamma^{-1}$ for $dt=0.01$, $0.0025$, $0.001$), as expected for the $O(\sqrt{dt})$ first-passage bias of the discrete scheme.

\emph{Cascades.} Two cascade simulations were run. Figure~\ref{fig:gate}(d) is a 10-stage chain (120 runs) used to display restoration. A separate 12-stage chain (1000 runs) at $\alpha=30^\circ$, $D/\Gamma=0.05$, with $\pm15^\circ$ jitter on every fresh input, was used for error statistics: $96.1\%$ of the 1000 twelve-stage computations were correct at every stage, so the probability that a fresh logical error occurs somewhere in 12 stages is $3.9\%$, an effective per-stage hazard rate of $0.33\%$. A wrong well, once entered, is itself restored (restoration is not error correction), and it propagates until a later input happens to mask it; counting every wrong-well stage output, propagated ones included, gives the $0.9\%$ of stage outputs that were wrong. Under the independent-error model the all-correct probability for $N$ stages is $(1-0.0033)^N$, i.e.\ $72\%$ at $N=100$; a longer chain therefore needs either a lower $D/\Gamma$ or occasional majority voting, exactly as in binary logic.

\paragraph{Amplitude--phase model.}
Replacing Eq.~\eqref{eq:phase} by the slow-flow equation for the complex amplitude, $\dot A=(g-\kappa-\mu|A|^2)A+\epsilon\bar A^{2}+Ke^{i\alpha}\sum_iA_i$, where $\epsilon\bar A^2$ is the $3\omega$ parametric term, gives the same truth table ($100\%$) and the same $25^\circ$ common-mode margin, with the output amplitude restored to its pump-on equilibrium value independently of the inputs.

\begin{figure}[tb]\centering
\includegraphics[width=0.9\textwidth]{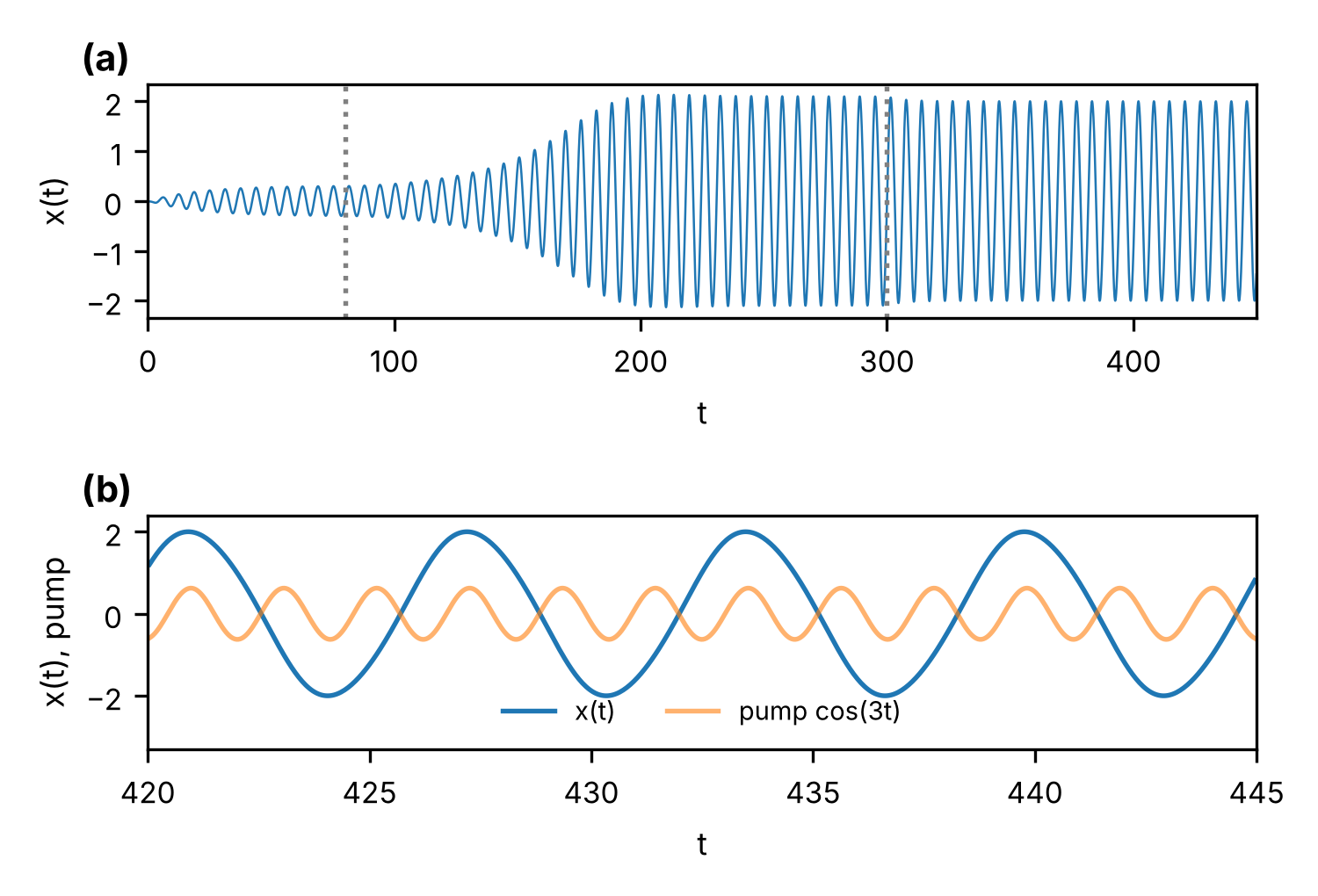}
\caption{\textbf{Time-domain gate.} Van der Pol oscillator with the saturated $s(x)\,x^2\cos3t$ pump, inputs $\{0^\circ,120^\circ\}$, $\alpha=30^\circ$. (a)~Full transient through the clock sequence (dotted lines: start of the pump ramp and release of the inputs). (b)~Period tripling in the locked state (three pump periods per output period); the output settles in the paper ($120^\circ$) well, the winner. Fig.~\ref{fig:dyn} adds the operating points, the capture probability and the amplitude-mismatch verification for the phase model.}
\label{fig:td}
\end{figure}

\paragraph{Time-domain model.}
Finally we integrate the unreduced van der Pol equation with a $3\omega$ pump, $\ddot x-\mu(t)(1-x^2)\dot x+x+\epsilon(t)\,s(x)\,x^2\cos3t=\sum_iF\cos(t+\theta_i+\alpha)$, where $s(x)=[1+(x/1.5)^4]^{-1}$ is a saturation factor that bounds the pump at large amplitude, with the same clock envelope (Fig.~\ref{fig:td}). Leading-order averaging with $x=\mathrm{Re}[A(t)e^{it}]$, neglecting the saturation factor $s(x)$, gives $\dot A=(\mu/2)(1-|A|^2/4)A+i(\epsilon/8)\bar A^2-i(F/2)\sum_je^{i(\theta_j+\alpha)}$: the pump enters with a factor $i$, which places the raw locked phases at $\theta^{\rm raw}=30^\circ+120^\circ k$, and the resonant injection with $-i$, a $90^\circ$ rotation of the forcing. Four phases must therefore be distinguished: the logical phase $120^\circ x$, the raw oscillator phase $\theta^{\rm raw}=\theta_{\rm ref}+120^\circ x$, the externally imposed forcing phase, and the physical coupling phase $\alpha_{\rm phys}$ of a connection between two oscillators. In the simulations reported here the inputs are imposed forcing phases, and the single calibration run (one input at $0^\circ$, $\alpha=0$) fixes $\theta_{\rm ref}$, which absorbs the constant offsets. When the raw output of one oscillator drives the next, the $-90^\circ$ rotation of the injection does not cancel between stages, so the physical coupling must supply $\alpha_{\rm phys}=\alpha+90^\circ$ (a quarter period at $\omega$) to obtain the logical bias $\alpha$; in the clocked network simulations of Sec.~\ref{sec:network}, which use the reduced models, this compensation is implicit. We stress the division of labour: the single gate is validated in all three models, whereas the coupled networks are simulated in the two reduced models only; a time-domain network, in which phase compensation and back-action act together, is left to future work. Period tripling is observed directly: the output runs at one third of the pump frequency, and---since a $3{:}1$ frequency ratio alone would also be produced by a free-running oscillator near $\omega$---phase locking is supported by the raw, unquantized readout phase $\arg\int x(t)e^{-it}dt$: for all nine inputs it lies within $34^\circ$ of one of three values $120^\circ$ apart from the calibrated reference, i.e.\ unambiguously inside the correct basin and never near a separatrix, and the residual offset shrinks to $13^\circ$ when the relaxation window is extended sixfold (Fig.~\ref{fig:s1raw}, Appendix~\ref{app:raw}), reflecting the slow phase relaxation of the weakly, saturably pumped full oscillator rather than a failure to lock. Successful operation, $100\%$ of trials, is observed at all four tested biases $\alpha=15^\circ,30^\circ,45^\circ,60^\circ$ (at $0^\circ$ the six distinct-input entries fail and at $90^\circ$ the three equal-input entries fail; $75^\circ$ was not sampled), so the successful biases span $15^\circ$--$60^\circ$ at the $15^\circ$ sampling, a range shifted by roughly $10^\circ$ relative to the $10^\circ$--$50^\circ$ window of the phase model; constant offsets are calibrated out, and the residual shift may arise from amplitude-dependent phase dynamics and higher-order effects, including the saturation factor, which is not small at the operating amplitude ($s(2)\simeq0.24$); a quantitative account requires an averaging analysis that retains these contributions. The time-domain model also reveals a design constraint absent from the reduced models: a too-strong pump destabilizes the oscillation (a parametric instability, which we have not analysed by Floquet methods), so the pump strength is bounded from above.

\section{Circuits}\label{sec:circuits}
Since a fixed phase shift costs no RPS gate in a phase-encoded system (it is a delay line, although one with its own area, latency and attenuation budget), we synthesized circuits under four resource models: $\rps$ with constants; $\rps$ and $\bar\rps$ with constants; and each of these with free shifts $x\mapsto x\pm1$. Two exhaustive searches were run (Sec.~\ref{sec:methods}). A breadth-first closure by \emph{depth} gives, for each model, the number of two-input functions reachable at each depth and the depth at which all $3^9=19{,}683$ are reached (Table~\ref{tab:closure}). A dynamic programme over expression \emph{size} gives the exact minimum number of gates in any expression tree (no shared subexpressions) for each target function (Table~\ref{tab:counts}); a circuit with sharing can only be smaller, so these are exact for trees and upper bounds for DAGs. The two searches answer different questions, and their answers differ: the minimal-depth expression for $\max$ with $\rps$ and constants has depth~7 and 28 gates even with shared subexpressions counted once, whereas the minimal-size tree has 14 gates at depth~8, so depth-minimal syntheses can be far from size-minimal. With free shifts all two-input functions are reached within depth~4, and a ternary half-adder requires 12 gates for the sum $(x+y)\bmod3$ and 2 for the carry $[x+y\ge3]$ (14 in all, the sum of two single-output minima rather than a proven minimum for the two-output circuit; the 15-gate depth-minimal version is the one simulated below); adding the mirror gate $\bar\rps$ brings the sum to 9, $\max$ and $\min$ to 4 each and equality to 7. Evaluating the 15-gate half-adder gate by gate on the amplitude--phase oscillator model, with every gate clocked and complex-amplitude noise $D_A=0.01$, returned the correct (sum, carry) for all nine inputs in 100/100 repetitions each (900/900; one-sided $95\%$ upper bound on the per-evaluation error of $0.33\%$). We note that in a phase-encoded system the $\Z_3$ addition $x+y$ itself is available without RPS gates, from a mixer (the phase of a product is the sum of the phases, as already exploited in Ref.~\cite{soma2009}), so a practical ALU would delegate linear operations to the physics and reserve RPS gates for the non-linear ones.

\begin{table}[htb]\centering
\caption{Exact minimum expression-tree sizes (number of gates, no sharing) of basic functions under four resource models, from an exhaustive search over expression size. Constants are free in all four models; shifts $x\pm1$ are free only in the two models that list them. The metric is gate count alone; input weights, shifts and references are not costed. Expressions are given in Appendix~\ref{app:expr}.}
\label{tab:counts}
\begin{tabular}{lccccccccc}
\toprule
Resources & $x{+}1$ & $x{+}2$ & $-x$ & $\max$ & $\min$ & sum & carry & equal & $x\succ y$\\
\midrule
$\rps$, constants & 4 & 8 & 6 & 14 & 14 & 19 & 6 & 13 & 11\\
$\rps,\bar\rps$, constants & 4 & 4 & 4 & 4 & 4 & 13 & 3 & 10 & 8\\
$\rps$, constants, shifts & 0 & 0 & 4 & 6 & 5 & 12 & 2 & 8 & 8\\
$\rps,\bar\rps$, constants, shifts & 0 & 0 & 3 & 4 & 4 & 9 & 2 & 7 & 7\\
\bottomrule
\end{tabular}
\end{table}

\begin{table}[htb]\centering
\caption{Number of two-input functions $\Z_3^2\to\Z_3$ reachable within each depth (cumulative, out of $19{,}683$).}
\label{tab:closure}
\begin{tabular}{lccccccc}
\toprule
Resources & $d{=}1$ & 2 & 3 & 4 & 5 & 6 & 7\\
\midrule
$\rps$, constants & 12 & 42 & 230 & 852 & 4408 & 15219 & 19683\\
$\rps,\bar\rps$, constants & 19 & 187 & 2621 & 19248 & 19683 & &\\
$\rps$, constants, shifts & 36 & 387 & 9225 & 19683 & & &\\
$\rps,\bar\rps$, constants, shifts & 63 & 1692 & 17757 & 19683 & & &\\
\bottomrule
\end{tabular}
\end{table}

\paragraph{Comparison with the mirror-symmetric majority element.}
The natural competitor on the same state space is the phasor-sum majority of the three-phase parametron~\cite{soma2009}: the output locks to the well nearest to $\sum_iw_ie^{i\theta_i}$, with no chiral bias, and is undefined when two or more symbols tie for the largest weighted count. We write $M(w_1[z_1],w_2[z_2],\dots)$ for such a gate fed with signal $z_k$ at weight $w_k$, and compare the two primitives under identical conventions (free constants and shifts, every signal defined for all inputs; Sec.~\ref{sec:methods}). Three facts emerge.

\emph{Unit weights.} With $x$, $y$ and the constants injected at unit weight, no such phasor-majority gate is defined for all nine input pairs: with both unshifted inputs injected at unit weight and each reference included at most once, every such sum ties for some input pair---the two-input tie of the mirror-symmetric element in another guise.

\emph{Weights $1$ and $2$.} Allowing a signal to be injected twice, or with doubled amplitude, changes this. With the unshifted $x$, $y$ and weighted constants, exactly twelve nontrivial total functions become single gates, among them $\max=M(2[x],2[y],1[1],2[2])$ and $\min=M(2[x],2[y],2[0],1[1])$, seven-input gates whose worst-case resultant is one input unit; with shifted copies $x\pm1$, $y\pm1$ admitted among up to three variable signals the number of nontrivial single-gate functions rises to 324. Starting from this single-gate library and restricting subsequent majority gates to two variable signals plus weighted constants, exhaustive composition reaches $9861$ of the $19{,}683$ two-input functions within depth~2, with $-x$ and the carry at depth~2 and equality and dominance at depth~3 in this restricted search (a search with three variable signals per gate reaches more, so these are lower bounds). Per gate the weighted majority is therefore the more expressive primitive, and for $\max$ and $\min$ it is cheaper than RPS in gate count (one gate against six or five with shifts, or four with both chiralities).

\begin{figure}[tb]\centering
\includegraphics[width=\textwidth]{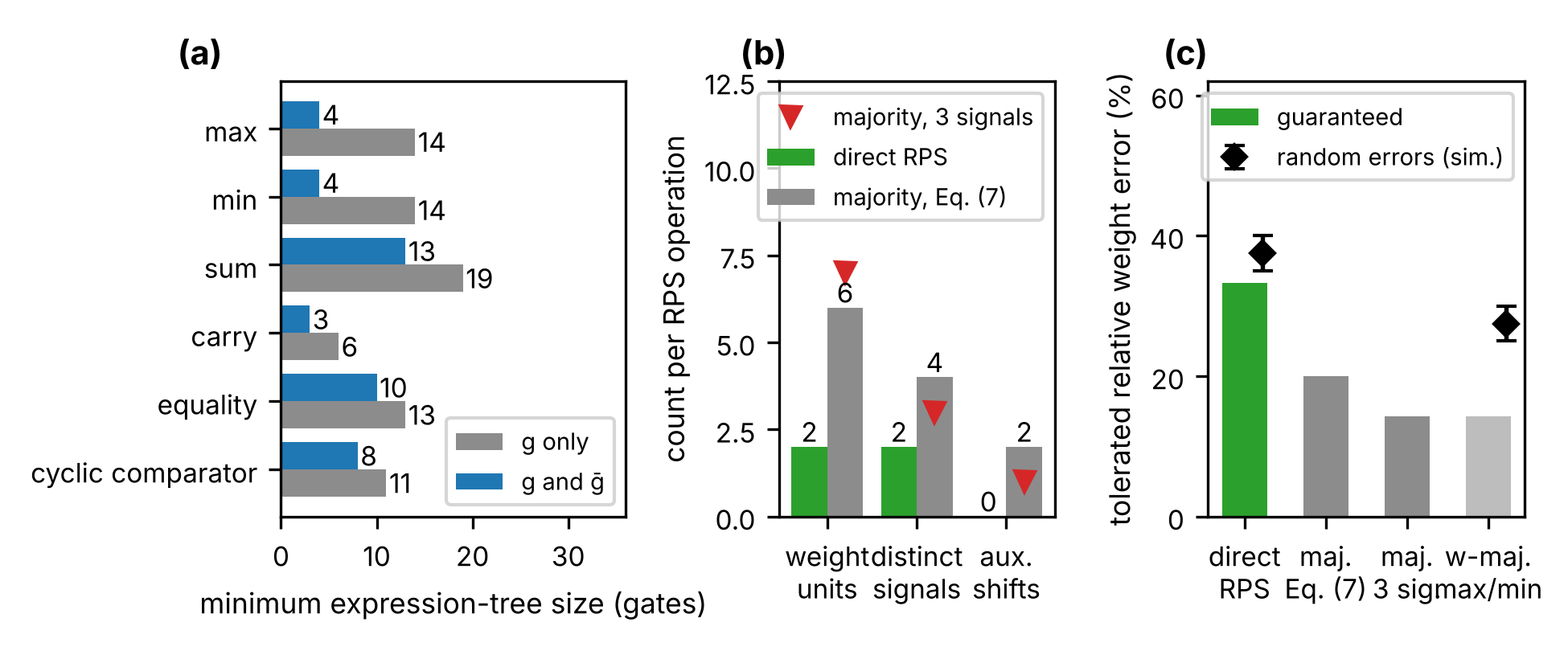}
\caption{\textbf{Computational comparison.} (a)~Exact minimum expression-tree sizes with one and with both chiralities (constants free, no auxiliary shifts; Table~\ref{tab:counts}). (b)~Resources of one RPS operation: the direct chiral gate against the minimum-weight majority construction of Eq.~\eqref{eq:majrps} and the three-signal form $M(3[x],2[x+1],2[y])$. (c)~Tolerated relative error on individual injection weights: guaranteed worst-case bounds for the same RPS operation ($1/3$ direct, $1/5$ for Eq.~\eqref{eq:majrps}, $1/7$ for the three-signal form) and for the weighted-majority $\max$/$\min$ ($1/7$), with the thresholds measured for independent random errors on the phase model (finite samples: 54 draws per error level).}
\label{fig:comp}
\end{figure}

\emph{The majority element can also compute RPS---with shifted copies.} Since $2+\omega=\sqrt3\,e^{i\pi/6}$ for $\omega=e^{2\pi i/3}$, the phasor sum $2\omega^x+\omega^{x+1}+2\omega^y+\omega^{y+1}=\sqrt3\,e^{i\pi/6}(\omega^x+\omega^y)$ is the equal-weight resultant of $x$ and $y$ rotated by exactly $30^\circ$, so
\begin{equation}
\rps(x,y)=M\big(2[x],1[x+1],2[y],1[y+1]\big),\qquad \bar\rps(x,y)=M\big(2[x],1[x-1],2[y],1[y-1]\big),
\label{eq:majrps}
\end{equation}
which we verified on the phase model (900/900 for each chirality at $\alpha=0$). An exhaustive enumeration of all integer-weight assignments over the nine signals $\{x,x\pm1,y,y\pm1,0,1,2\}$ with total weight at most six confirms that Eq.~\eqref{eq:majrps} is the unique minimum-total-weight realization of the RPS operation in this architecture (no assignment of total weight five or less succeeds). If weights larger than two are allowed, a three-signal alternative exists, $\rps(x,y)=M(3[x],2[x+1],2[y])$, which trades one additional weight unit for one fewer injected signal and one fewer auxiliary shift; for $M(a[x],b[x+1],c[y])$ the condition is $\max(b,c)<a<b+c$, and $(3,2,2)$ is the smallest solution. This is not in conflict with Theorem~\ref{thm:chiral}: the fixed shift $+1$ is itself a reflection-breaking element (reflection maps it to $-1$), and the identity simply moves the chirality from the coupling phase into the asymmetric use of a delay line. What the identities quantify is the cost of doing so [Fig.~\ref{fig:comp}(b)]: six integer weight units, four distinct injected signals and two auxiliary shifts (or seven units, three signals and one shift), against two unit-weight inputs, no shift and no reference for the direct chiral gate; the weight unit is a discrete bookkeeping metric, not a measure of injected power. Indeed, at the level of ideal linear coupling the direct chiral gate and the four-signal construction of Eq.~\eqref{eq:majrps} are dynamically equivalent: since $\sum_{\rm maj}=\sqrt3\,e^{i\pi/6}(A_x+A_y)$, rescaling the majority-based coupling by $1/\sqrt3$ reproduces the injection term of the direct chiral gate exactly (the three-signal construction, $(3+2\omega)A_x+2A_y$, reproduces the truth table but not this exact equivalence). The distinction lies in how the required reflection breaking is physically implemented, not in an intrinsic difference between the ideal dynamics. Amplitude tolerance follows the same pattern [Fig.~\ref{fig:comp}(c)]. For the same RPS operation, independent bounded errors $\pm\eta$ on the individual injection weights are tolerated up to $\eta<1/3$ by the direct gate (Eq.~\eqref{eq:ampl}), up to $\eta<1/5$ by Eq.~\eqref{eq:majrps} (worst case at the input $(0,1)$, counts $3$ against $2$) and up to $\eta<1/7$ by the three-signal form; if instead the copies of each input share a common source-amplitude error, the four-signal construction of Eq.~\eqref{eq:majrps} inherits the $1/3$ tolerance of the direct gate, whereas the three-signal construction tolerates $1/5$ ($\tfrac12<A_y/A_x<\tfrac32$), thus the direct gate and Eq.~\eqref{eq:majrps} differ only in their tolerance to independent link errors, whereas the three-signal construction is also less tolerant of source-amplitude mismatch. For the weighted-majority $\max$ and $\min$ the same tie argument gives $\eta<1/7$ (worst cases at $(1,2)$ and $(0,1)$); with independent uniform random errors on every weight the measured success stays at $100\%$ up to $\pm25\%$ ($99.9\%$) and drops to $96\%$ at $\pm30\%$ for the weighted-majority $\max$, and stays at $100\%$ up to $\pm35\%$ and drops to $98\%$ at $\pm40\%$ for the direct RPS gate, so the random-error thresholds are $\pm25$--$30\%$ and $\pm35$--$40\%$. The $\max$/$\min$ figures are primitive-level, not a comparison of complete circuits for the same function.

The distinction between the two primitives is thus not gate count but resource economy and symmetry: RPS is total with two equal-weight inputs and no reference, it is, by Proposition~\ref{prop:unique}, the only commutative, conservative, $\Z_3$-equivariant two-input primitive up to reflection, and its handedness is a single coupling phase rather than a pattern of weights and delays. Which of the two is cheaper for a given circuit depends on the function, and a benchmark on a full network must count both gates and input units; Table~\ref{tab:counts} and Fig.~\ref{fig:comp}(a) measure the advantage of programmable chirality relative to RPS alone, not relative to majority logic.

\section{A coupled network with fan-out and back-action}\label{sec:network}
\begin{figure}[tb]\centering
\includegraphics[width=\textwidth]{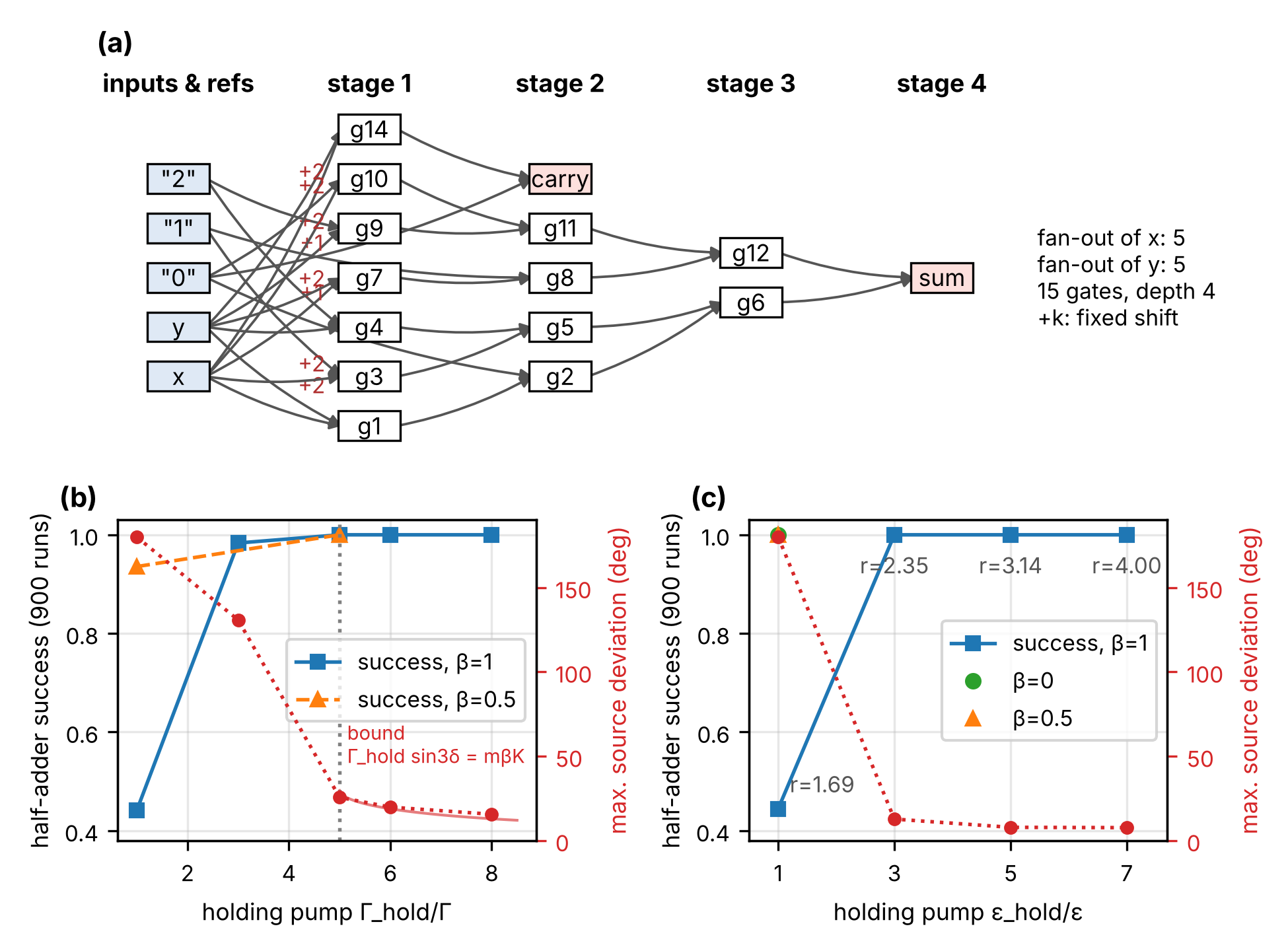}
\caption{\textbf{Half-adder as a coupled 20-oscillator network.} (a)~Topology: inputs $x,y$, the three reference oscillators and the 15 gates (depth-minimal sum and carry of Appendix~\ref{app:expr}); edges carry the fixed shifts of the circuit; stages are clocked in turn (pre-hold, pump ramp, hold, release) while every finished oscillator is kept on by the holding pump. (b)~Phase model: success over 900 evaluations (left axis) and largest excursion of any finished oscillator from its well (right axis) versus $\Gamma_{\rm hold}$ at $\beta=1$ (potential coupling), with $\beta=0.5$ for comparison; the dotted line is $\Gamma_{\rm hold}=m\beta K$ for the largest fan-out $m=5$, and the red curve the bound $\delta_{\max}$ of Eq.~\eqref{eq:hold} ($K=\Gamma$, $\alpha=30^\circ$, $D/\Gamma=0.01$); the panel is a holding-pump sweep at fixed $\beta$, and the $\beta=0$ and $0.25$ results ($900/900$ at $\Gamma_{\rm hold}=\Gamma$) are given in the text. (c)~Amplitude--phase model, $\beta=1$: success and largest excursion versus the holding pump $\epsilon_{\rm hold}/\epsilon$, with the resulting steady amplitude $r$ of the held oscillators; $\beta=0$ and $0.5$ at $\epsilon_{\rm hold}=\epsilon$ for comparison.}
\label{fig:net}
\end{figure}

The gate-by-gate evaluation above, like the cascade of Fig.~\ref{fig:gate}(d), treats every input as an ideal clamped source. In a real network a source oscillator drives several targets (fan-out) and, unless the coupling is buffered, is driven back by them. We therefore simulated the 15-gate half-adder as a single network of 20 phase oscillators (two inputs, three constant references and fifteen gates; depth 4; largest fan-out $m=5$, on the input $x$), all integrated simultaneously with Eq.~\eqref{eq:phase} on every node (Fig.~\ref{fig:net}; Sec.~\ref{sec:methods}). The gates of depth $d$ are clocked together, and every oscillator that has finished its stage is kept on by a \emph{holding pump} $\Gamma_{\rm hold}$. The coupling on a bond $j\to i$ exerts the torque $K\sin(\theta_j+\varphi_{ij}-\theta_i+\alpha)$ on the target, where $\varphi_{ij}$ is the fixed shift of the circuit, and a back-action $-\beta$ times that torque on the source. Thus $\beta=0$ is the unidirectional coupling of mechanism~(a), realized by a buffer or an isolator, and $\beta=1$ is exactly the potential coupling of mechanism~(b), $V_{ij}=-K\cos(\theta_j+\varphi_{ij}-\theta_i+\alpha)$, for which the two coupling torques are equal and opposite.

With $\Gamma_{\rm hold}=\Gamma$ the network returns 900/900 correct (sum, carry) pairs at $\beta=0$ and $0.25$, $842/900$ at $\beta=0.5$ and only $397/900$ at $\beta=1$ [Fig.~\ref{fig:net}(b)]: the reciprocal network fails not because the gate is wrong but because finished stages are pulled out of their wells by the stages they feed---the largest phase excursion of a finished oscillator from its well, monitored throughout the run, is $19^\circ$ at $\beta=0$ but $180^\circ$ (a switch) at $\beta=1$. The remedy follows from a one-line estimate. A finished source held at phase deviation $\delta$ from its well obeys $\dot\delta=-\Gamma_{\rm hold}\sin3\delta+F_{\rm back}(t)$ with $|F_{\rm back}|\le m\beta K$ from its $m$ targets, so, in the absence of noise, a source that starts within $|\delta|\le\delta_{\max}$ of its well stays there for all input combinations if
\begin{equation}
\Gamma_{\rm hold}\sin(3\delta_{\max})>m\beta K ,\qquad 0<\delta_{\max}\le30^\circ ,
\label{eq:hold}
\end{equation}
and the weakest form, $\Gamma_{\rm hold}>m\beta K$, is the weakest pump requirement within this family of invariant-interval bounds, obtained at $\delta_{\max}=30^\circ$ (the pure-pump basin half-width is $60^\circ$, so even this form confines the deviation to half a basin). Equation~\eqref{eq:hold} is a sufficient condition for noiseless local phase retention of a finished stage; it does not by itself guarantee the capture of downstream stages, bound the noise-induced escape, or certify the whole circuit, which is why we test it on the network. For $m=5$, $\beta=1$, $K=\Gamma$ the sufficient retention condition is $\Gamma_{\rm hold}>5\Gamma$, and indeed the success rises to $885/900$ at $\Gamma_{\rm hold}=3\Gamma$ (excursions up to $131^\circ$) and reaches $900/900$ at $5\Gamma$, $6\Gamma$ and $8\Gamma$, where the largest excursions, $26^\circ$, $20^\circ$ and $16^\circ$, follow the bound $\delta_{\max}=\tfrac13\arcsin(m\beta K/\Gamma_{\rm hold})=30^\circ$, $19^\circ$ and $13^\circ$ up to the noise and the transients of the stage hand-over; at $\beta=0.5$ (bound $2.5\Gamma$) the success is $900/900$ at $\Gamma_{\rm hold}=5\Gamma$ with excursions of $13^\circ$. Equation~\eqref{eq:hold} is sufficient, not necessary (the back-action torques rarely all align), and it is the design rule for the potential-coupled route: a conservative design criterion is to choose the holding-pump strength above the maximum total back-action torque exerted on a finished stage, with the margin set by the phase error the next stage can absorb, $\Gamma_{\rm hold}/\Gamma>m\beta(K/\Gamma)/\sin3\delta_{\max}$. In a clocked parametron architecture this is the usual requirement that a stage driving $m$ loads be pumped harder, and it provides a conservative bound on the allowable fan-out at a given restoring-strength budget.

\emph{Amplitude--phase network.} Because a stronger pump changes the amplitude as well as the phase stiffness of a real oscillator, we repeated the network simulation with the slow-flow amplitude model of Sec.~\ref{sec:numerics} on every node, $\dot A_i=(g_i-\kappa-\mu|A_i|^2)A_i+\epsilon_i\bar A_i^2+\sum_{j\to i}Ke^{i\chi_{ij}}A_j+\beta\sum_{i\to k}Ke^{-i\chi_{ki}}A_k+\eta_i$, where $\chi_{ij}=\varphi_{ij}+\alpha$ and the $\beta$ term is the Hermitian-conjugate back-action that makes the coupling at $\beta=1$ derivable from an energy. Finished oscillators are held by a pump $\epsilon_{\rm hold}=\epsilon,3\epsilon,5\epsilon,7\epsilon$, which raises their steady amplitude from $r=1.69$ to $2.35$, $3.14$ and $4.00$ [Fig.~\ref{fig:net}(c)]. The outcome is the same as in the phase model: $900/900$ at $\beta=0$ and $\beta=0.5$ with $\epsilon_{\rm hold}=\epsilon$, $400/900$ at $\beta=1$, and $900/900$ at $\beta=1$ for every stronger holding pump (as in Sec.~\ref{sec:circuits}, $900/900$ means no error observed, with a one-sided $95\%$ upper bound of $0.33\%$ on the per-evaluation error), with the largest excursions of finished stages falling from $180^\circ$ to $13^\circ$, $8^\circ$ and $8^\circ$. The held amplitude is the steady state of the slow flow at a well bottom, $r_{\rm eq}=[\epsilon_{\rm hold}+\sqrt{\epsilon_{\rm hold}^2+4\mu(g-\kappa)}]/2\mu$, which gives $1.69$, $2.35$, $3.14$ and $4.00$ for the four pumps, and the phase of a finished source $i$ obeys $\dot\theta_i=-\epsilon_{\rm hold}r_i\sin3\theta_i+\beta\sum_{i\to k}K(r_k/r_i)\sin(\theta_k-\theta_i-\chi_{ki})+\xi_i$, so the amplitude-model form of Eq.~\eqref{eq:hold} is $\epsilon_{\rm hold}r_i\sin(3\delta_{\max})>\beta\sum_{i\to k}Kr_k/r_i$; since the amplitudes are themselves dynamical variables, this inequality provides a deterministic retention guarantee only if it holds throughout the relevant clocking interval. The holding-pump-induced increase in the source amplitude helps in three ways: the holding pump raises the source amplitude, which stiffens its phase ($\Gamma_{\rm eff}=\epsilon_{\rm hold}r_i$), weakens the back-action relative to it (the torque scales as $r_k/r_i$), and reduces the effective phase diffusion of additive amplitude noise, $D_\theta=D_A/r_i^2$ (from $0.0035$ at $r=1.69$ to $0.0006$ at $r=4.00$ for $D_A=0.01$), so that the two models with the same nominal $D$ are not at the same phase-noise level. Thus $\epsilon_{\rm hold}=3\epsilon$, for which $\Gamma_{\rm eff}=3.5$ is just below the bound $\beta\sum_kKr_k/r_i\simeq3.6$, already succeeds. The phase-only stability condition is conservative for the amplitude model in this regime; what it does not include is the upper limit on the pump set by the parametric instability of the full oscillator (Sec.~\ref{sec:numerics}), which bounds the usable fan-out from the other side.

\section{Beyond three states}\label{sec:zq}
\begin{figure}[tb]\centering
\includegraphics[width=0.9\textwidth]{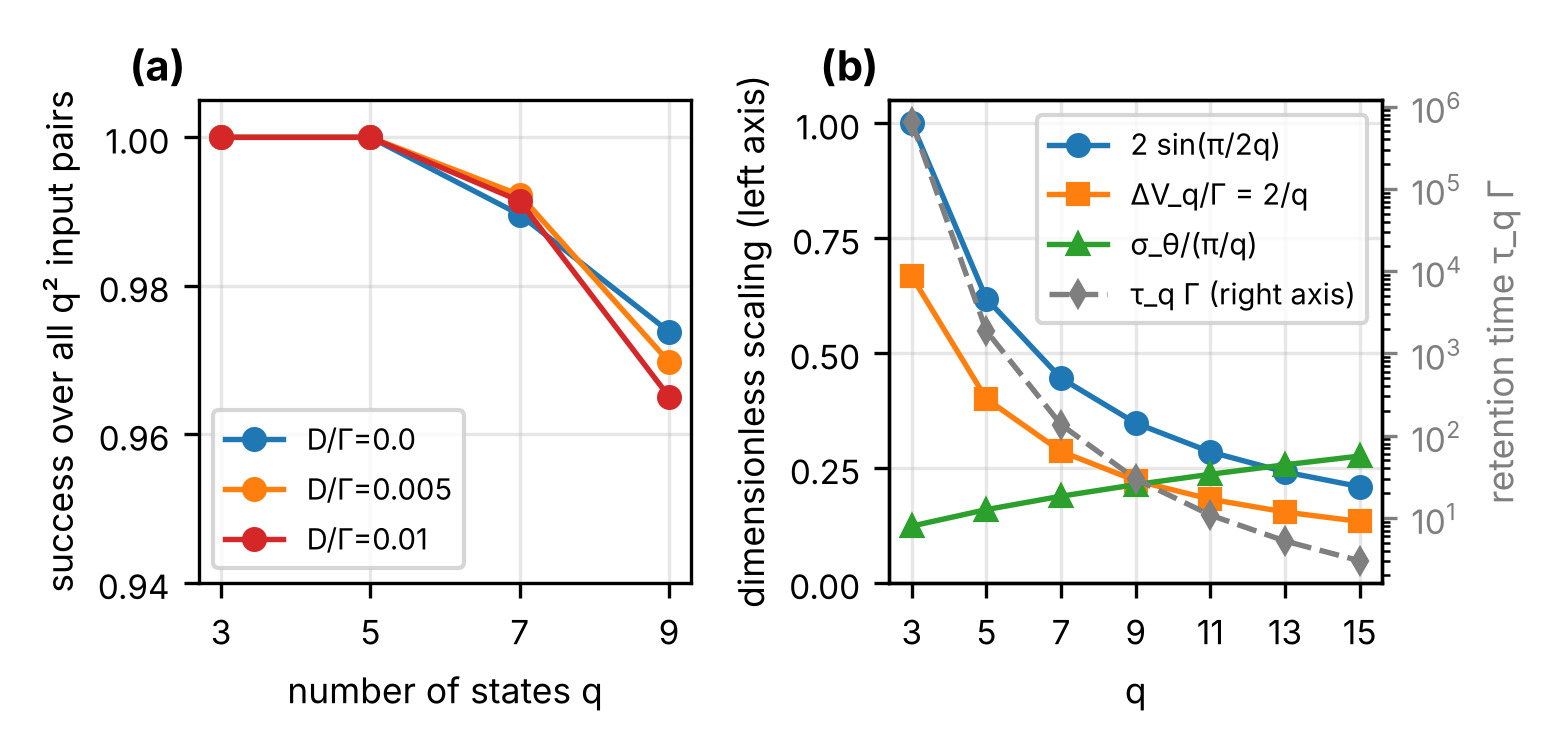}
\caption{\textbf{$q$-state cyclic tournament gate.} (a)~Success over all $q^2$ input pairs (100 trials each) of the separation-biased gate for $q=3,5,7,9$ at three noise levels. (b)~Scaling with $q$ of the minimum resultant, the barrier height, the phase fluctuation relative to the basin half-width at $D/\Gamma=0.05$, and (right axis) the weak-noise retention time $\tau_q$; the exact expression $\tau_q=(2\pi^2/q^2D)\,I_0^2(\Gamma/qD)$ holds at all noise strengths.}
\label{fig:zq}
\end{figure}

Proposition~\ref{prop:unique} and Theorem~\ref{thm:chiral} hold for every odd $q$, and one may ask whether Eq.~\eqref{eq:phase} with $\sin3\theta\to\sin q\theta$ and states $\theta_x=2\pi x/q$ implements a $q$-state cyclic tournament gate. Write the logical separation of two inputs as $d=y-x\pmod q$, $d\in\{-\tfrac{q-1}2,\dots,\tfrac{q-1}2\}$, and the corresponding angle as $\Delta\theta=2\pi d/q$. The natural choice is the \emph{shortest-arc} tournament, in which the state ahead on the shorter arc wins ($y$ if $d>0$). A fixed phase bias cannot implement the shortest-arc tournament for odd $q\ge5$; more generally, it cannot realize any conservative binary operation through phase-only readout:
\begin{proposition}[Fixed-bias obstruction]\label{prop:fixed}
For odd $q\ge5$, no deterministic readout of the phase of an equal-weight two-input phasor sum, with any constant bias, realizes a conservative binary operation on $\Z_q$.
\end{proposition}
\begin{proof}
The inputs $(x+1,x+1)$ and $(x,x+2)$ have phasor sums $2e^{i\theta_{x+1}}$ and $2\cos(2\pi/q)\,e^{i\theta_{x+1}}$, which for $q\ge5$ (where $\cos(2\pi/q)>0$) have the same phase and differ only in amplitude. Any readout of the phase, biased or not, therefore returns the same output for both, but conservativity requires $x+1$ for the first and $x$ or $x+2$ for the second. (For $q=3$, $\cos(2\pi/3)<0$ flips the second resultant to the opposite separatrix and the argument does not apply.)
\end{proof}
This is a no-go theorem for the minimal architecture---equal-weight phasor sum, constant bias, phase-only readout---and it singles out $q=3$ as the unique nontrivial cyclic alphabet for which that architecture suffices; it does not exclude other $q$-state realizations, such as higher-harmonic or nonlinear couplings. For $q=5$ with $\alpha=30^\circ$ ($<36^\circ$) the simulation accordingly returns the midpoint $1$ for inputs $(0,2)$ in 200/200 trials. Within the phasor-sum architecture the obstruction disappears if the bias depends on the input separation: with $\alpha(d)=\pi|d|/q=|\Delta\theta|/2$ the resultant of any pair is rotated onto the winner's well, $\dot\theta=-\Gamma\sin q\theta+K\,\mathrm{Im}[S_qe^{-i\theta}]$ with $S_q=(e^{i\theta_x}+e^{i\theta_y})e^{i\pi|d|/q}$, which in hardware means a coupling whose lag is set by the measured phase difference. With the same clock as for $q=3$ this reproduces all tested truth-table entries without observed errors for $q=3$ and $5$ ($100$ trials per entry), and with success rates of $99.0$--$99.2\%$ for $q=7$ and $96.5$--$97.4\%$ for $q=9$ ($D/\Gamma=0$, $0.005$, $0.01$; Fig.~\ref{fig:zq}).

The degradation with $q$ follows from three scalings. The smallest resultant, for the widest separation, is $R_{\min}=2\sin(\pi/2q)\simeq\pi/q$, so the worst-case capture rate $KR_{\min}$ falls as $1/q$; since the target basin $\pm\pi/q$ also narrows, Eq.~\eqref{eq:capture} with $(\ell,u)=(\mp\pi/q)$ gives the pre-hold needed for a capture probability $P_0$ as $T=(KR)^{-1}\ln[\tan(\pi P_0/2)/\tan(\pi/2q)]$, i.e.\ $KT=4.7$, $8.5$, $12.7$ and $17.0$ for $P_0=0.99$ at $q=3,5,7,9$, growing as $q\ln q/\pi$ for large $q$; the fixed pre-hold $T=8/\Gamma$ used here is thus the main reason for the decline in Fig.~\ref{fig:zq}(a). The pump potential $-(\Gamma/q)\cos q\theta$ has barrier $\Delta V_q=2\Gamma/q$ and curvature $q\Gamma$ at the well bottom, so the phase fluctuation in a well is $\sigma_\theta^2=D/q\Gamma$---smaller for larger $q$---but the basin half-width is $\pi/q$, so the fluctuation relative to the margin, $\sigma_\theta/(\pi/q)=\pi^{-1}\sqrt{qD/\Gamma}$, grows as $\sqrt q$. The retention time in the weak-noise limit is $\tau_q\simeq(\pi/q\Gamma)\exp(2\Gamma/qD)$, which at $D/\Gamma=0.05$ falls from $6.5\times10^5\,\Gamma^{-1}$ at $q=3$ to $1.9\times10^3\,\Gamma^{-1}$ at $q=5$ and $30\,\Gamma^{-1}$ at $q=9$ [Fig.~\ref{fig:zq}(b)]; at $q=9$ the barrier is only $4.4D$, so the last value is an asymptotic estimate. Maintaining a fixed relative margin and activation barrier at fixed noise strength therefore requires the effective restoring strength to scale as $\Gamma\propto q$; the corresponding physical pump power depends on the oscillator platform, so no claim about the energy efficiency of ternary logic follows from this scaling alone. Within this minimal phasor-sum architecture, larger cyclic alphabets require an input-dependent bias or a more general nonlinear coupling, and lose margin as $1/q$.

\section{Discussion and outlook}
\paragraph{Why this is not ``just another MVL''.}
Classical MVL~\cite{post1921,miller2007} is built on a total order; its primitives $\min,\max$ always have a largest element and cannot, as primitives, express a non-transitive relation. The parametron~\cite{goto1959} and modern oscillator Ising machines~\cite{wang2019} are two-phase ($\Z_2$) systems. The closest antecedent is the three-phase parametron of Soma and Soma~\cite{soma2009}, a phasor-sum majority element with cyclic negation supplied by $2\pi/3$ phase shifts, which with constants and multiplexers is also functionally complete; it is mirror-symmetric, its two-distinct-input case is declared undefined, and the present gate is what one obtains by adding to it the chirality that Theorem~\ref{thm:chiral} shows to be necessary, which turns ``undefined'' into ``the winner''. The gain is not completeness---majority with constants already has it---and, as the comparison in Sec.~\ref{sec:circuits} shows, not gate count either; it is a two-input primitive that is total with equal-weight inputs, restoring, and non-transitive, which is what makes the cyclic algebra of Sec.~\ref{sec:gate} available. Three-phase Potts machines~\cite{honari2020,gonul2024} likewise use the three locked phases, but as spins in an energy to be minimized, not as logic values to be combined. It is worth separating three contributions that are easily conflated. Restoration and the equal footing of the three states come from phase encoding with pump-induced multistability, and are shared with the three-phase parametron and with phase-based binary logic~\cite{soma2009,wang2014}. Functional completeness of the cyclic tournament is a known algebraic fact~\cite{kearnes2009}, here made constructive. What RPS adds is deterministic two-input winner selection, and the statement that this requires reflection breaking (Theorem~\ref{thm:chiral}), together with its converse: one physical parameter, the sign of $\alpha$, selects between the two operations that Proposition~\ref{prop:unique} allows.

\paragraph{Where an advantage can be expected.}
Trits carry $\log_2 3=1.58$ bits and no complexity class changes; we do not claim asymptotic speed-ups. Advantages are to be sought in radix economy (radix 3 minimizes radix$\times$digits under a cost model linear in the radix), in problems whose structure is $\Z_3$-symmetric or intrinsically non-transitive (graph 3-colouring, three-state Potts optimization, cyclic preferences), in the depth-one $n$-input decision of the weighted gate (a chiral majority; set-RPS needs the one-hot pre-stage), and in chirality-programmable circuits (Table~\ref{tab:counts}). The comparison with the weighted majority element in Sec.~\ref{sec:circuits} shows that gate count alone will not decide between the two primitives; a fair benchmark must count gates, input units, shifts, references, depth, energy and error rate under the same conventions on a full coupled network. Section~\ref{sec:network} is a first step on such a network, and its design rule, Eq.~\eqref{eq:hold}, is the kind of constraint the benchmark must include.

\paragraph{Implementations.}
Injection-locked $\div3$ frequency dividers are standard RF blocks, so a CMOS realization with an on-chip three-phase pump distribution is within reach of a university multi-project-wafer run; period-tripling oscillations have already been demonstrated in a driven superconducting resonator~\cite{svensson2017}. At the material level, \emph{ferroaxial} order in crystals possessing a threefold axis, realized in RbFe(MoO$_4$)$_2$, NiTiO$_3$ and 1T-TaS$_2$~\cite{jin2020,hayashida2020,liu2023}, provides a possible route to the reflection-breaking interactions required by Theorem~\ref{thm:chiral}: ferroaxial order breaks the mirror planes parallel to the principal axis and the twofold axes perpendicular to it while preserving time reversal and, in centrosymmetric hosts, inversion~\cite{kimura2026}, which can supply the required reflection breaking when that spatial symmetry acts as $\theta\to-\theta$ on the encoded order parameter; meanwhile three-state ($\Z_3$ Potts) nematic order with electrical switching exists in Fe$_{1/3}$NbS$_2$~\cite{little2020,nair2020}. A crystal combining a $\Z_3$ order parameter $\Psi=\rho e^{i\theta}$ with a ferroaxial order parameter $Q_A$ could host the chiral coupling of mechanism~(b) through a bond free energy $F_{ij}=-J\,\mathrm{Re}(\Psi_i^*\Psi_j)-\lambda Q_A\,\mathrm{Im}(\Psi_i^*\Psi_j)$, which at fixed amplitude is $-\rho^2\sqrt{J^2+(\lambda Q_A)^2}\cos(\theta_j-\theta_i-\alpha)$ with $\alpha=\mathrm{atan2}(\lambda Q_A,J)$; whether the term is allowed must be checked against the crystal class bond by bond, and this, with the evaluation of $\lambda$, is left to a separate study.

\paragraph{Quantum extension.}
The reversible RPS gate $U_g:|a,b,c\rangle\mapsto|a,b,c+\rps(a,b)\rangle$ is a non-linear permutation over $\Z_3$ and hence lies outside the qutrit Clifford group ($U_g^\dagger Z_cU_g=\omega^{\rps(a,b)}Z_c$ is not a Pauli operator); since $U_g$ is non-Clifford, adjoining it to the multi-qutrit Clifford gate set yields approximate universality, by the general result for odd-prime local dimension~\cite{campbell2012} (Appendix D there, based on the maximality of the Clifford group~\cite{nebe2001}), in the same way as the qutrit $\pi/8$ gate does~\cite{howard2012}. Since $\rps(a,b)=a+[\,b-a=1\,]$, the gate factorizes as
\begin{align}
|a,b,c\rangle\;&\xrightarrow{\;\mathrm{CSUM}_{a\to c}\;}\;|a,\,b,\,c+a\rangle\;\xrightarrow{\;\mathrm{CSUM}^{-1}_{a\to b}\;}\;|a,\,b-a,\,c+a\rangle\nonumber\\
&\xrightarrow{\;C_{|1\rangle}X_3\;}\;|a,\,b-a,\,c+a+[b-a=1]\rangle\;\xrightarrow{\;\mathrm{CSUM}_{a\to b}\;}\;|a,\,b,\,c+\rps(a,b)\rangle,
\end{align}
where $\mathrm{CSUM}$ is the Clifford controlled-sum and $C_{|1\rangle}X_3$ a cyclic shift of the target conditioned on the control occupying the single level $|1\rangle$: the whole non-Clifford content is one level-selective controlled shift, which could be implemented with Rydberg-blockade conditional operations and a multilevel pulse sequence in a qutrit encoding on hyperfine or Zeeman levels. The natural oscillator host is the three-photon Kerr parametric oscillator, recently realized with three-component cat states~\cite{kwon2026}, analysed as a dephasing-protected qutrit~\cite{bruno2026}, and predicted to support a controllable chiral circulation implementing $X_3^{\pm1}$~\cite{vijaywargia2026} (a theoretical proposal with an experimental protocol); an entangling two-qutrit gate completing a universal Kerr-cat qutrit gate set has also been constructed theoretically~\cite{bruno2026}; by analogy with bias-preserving Kerr-cat gates~\cite{grimm2020,puri2020} we conjecture that an RPS gate realized by a chiral coupling between such oscillators, which moves the target only between wells, is bias-preserving. Coupled period-tripling oscillators have so far been studied only with symmetric couplings~\cite{lorch2019}; a phase-shifted or synthetic-flux coupling is the required ingredient, and the gate fidelity, leakage and the conjecture are left to a separate study. Rydberg chains with a two-site blockade radius order into $\Z_3$ crystals described by the chiral clock model~\cite{bernien2017,fendley2012,keesling2019}, which belongs to the same symmetry class ($C_3$ without reflection) as Eq.~\eqref{eq:phase}, although the dissipative dynamics is not simply its classical limit.

\section{Conclusion}
Cyclic dominance provides a concrete example of how the symmetry of a physical state space constrains the logical operations it can support. Reflection breaking is necessary for deterministic, commutative and conservative binary operations that respect cyclic-translation symmetry, which exist only on odd cyclic alphabets, and three states permit a particularly simple realization through a constant coupling-phase bias. In period-tripling oscillators this bias programs the direction of dominance, and pump-induced multistability provides the restoration needed to compose elementary operations. The exact circuit syntheses quantify the computational consequences of programmable chirality, the comparison with the phasor-majority element locates the advantage of the chiral gate in resource economy rather than gate count, and the coupled-network simulations identify holding-pump control as the mechanism that suppresses back-action errors in reciprocally coupled networks. Together these results describe a route to physical computation in which symmetry is not merely a property of the underlying device but an adjustable ingredient of its logical function.

\section{Methods}\label{sec:methods}
\paragraph{Closure and minimum tree size.}
Functions $\Z_3^2\to\Z_3$ are encoded as base-3 integers in $[0,3^9)$. For the depth closure (Table~\ref{tab:closure}), starting from projections (and constants, and $x\pm1$ where stated), the gate is applied to all pairs until no new function appears; parents are stored to recover minimal-depth expressions. For the minimum tree size (Table~\ref{tab:counts}) we compute $S_n$, the set of functions computable by some expression tree with exactly $n$ gates, as $S_0=\mathcal C(\{x,y,0,1,2\})$ and $S_n=\mathcal C\big(\bigcup_{i+j=n-1}\bigcup_{\gamma\in\mathcal G}\{\gamma(u,v):u\in S_i,v\in S_j\}\big)$, where $\mathcal G=\{\rps\}$ or $\{\rps,\bar\rps\}$ is the gate set of the model and $\mathcal C(S)=\{f+k:f\in S,k\in\Z_3\}$ is the shift closure when shifts are free and the identity otherwise; each function is assigned the smallest $n$ at which it appears. This is exact because every tree of $n$ gates has a root whose two subtrees have $i+j=n-1$ gates. For the majority comparison (Sec.~\ref{sec:circuits}) a gate is the nearest-well function of $\sum_iw_ie^{i\theta_i}$, kept only if it is defined (unique maximal count) for all nine inputs. Three resource models were enumerated for single gates: both unshifted inputs $x$ and $y$ injected at unit weight, with each reference included at most once (no total function under this restriction); $x$ and $y$ unshifted with weights $0$--$2$ and the constants with weights $0$--$2$ (12 nontrivial total functions, ``nontrivial'' meaning dependent on both inputs); and up to three signals from $\{x,x\pm1,y,y\pm1\}$ with weights $1$--$2$ plus weighted constants (324). The depth-closure search started from the single-gate library of the third model, but subsequent compositions were restricted to two variable signals with weights $1$--$2$ plus weighted constants; it was exhaustive under this restriction to depth~2 and, at depth~3, limited to pairs in which one signal is an input or its cyclic shift. The amplitude-error thresholds of Fig.~\ref{fig:comp}(c) were measured on the phase model with independent uniform relative errors on every input weight, 54 random draws per error level.
\paragraph{Network.}
Twenty oscillators (inputs $x,y$; references $0,1,2$; fifteen gates) are integrated simultaneously with Eq.~\eqref{eq:phase}, $K=\Gamma=1$, $\alpha=30^\circ$, $D=0.01$, $dt=0.01$. For each depth $d=1,\dots,4$ in turn: pre-hold $8$, pump ramp $10$, hold $4$, release and relax $8$ (units $\Gamma^{-1}$), with the coupling into depth-$d$ gates on during the first 22 units; inputs, references and finished gates are pumped at $\Gamma_{\rm hold}$ throughout. Back-action $-\beta$ times the target torque is applied to every source. Each of the nine inputs is run with 100 random initial phases of the gate oscillators. The excursion of a finished oscillator is $|\theta_i-\theta_i^{\rm well}|$ sampled every $0.1\,\Gamma^{-1}$, where $\theta_i^{\rm well}$ is the well nearest to its phase at the end of its own stage (not the intended logical value, so a stage that locked into a wrong well is counted as retained); the sum and carry are both read after the last stage, at the end of the whole clock sequence. The amplitude--phase network uses $g_0=3$, $\kappa=\mu=1$, $\epsilon=0.5$, $K=1$, $\alpha=30^\circ$, complex-amplitude noise strength $D_A=0.01$ (the effective phase diffusion is $D_A/r^2$), the same pre-hold, ramp and hold durations as the phase model but a relaxation duration of $10$ rather than $8$ (as in the single-gate slow-flow runs), with the gain and pump of the active stage ramped together, inputs and references initialized at the held steady amplitude, and the holding pump $\epsilon_{\rm hold}$ applied with $g_0$ to every finished oscillator.
\paragraph{First passage.}
Trajectories start at the well bottom $\theta=0$ with the pump on and no input, are integrated by Euler--Maruyama with $dt=0.0025$ (and $0.01$, $0.001$ for the time-step check), and are stopped at the first sample with $|\theta|\ge\pi/3$; the mean over 4000 trajectories is reported with its standard error, and no trajectory was censored (maximum run time 25 times the exact mean). The exact value is the double integral quoted in Sec.~\ref{sec:numerics}, evaluated by adaptive quadrature and checked by integrating the backward equation $D\tau''-V'\tau'=-1$ with $\tau'(0)=0$, $\tau(\pi/3)=0$; the retention time is the same integral with the upper limit $2\pi/3$, which factorizes by the symmetry of $V$ into $(2/D)[\int_0^{\pi/3}e^{V/D}][\int_0^{\pi/3}e^{-V/D}]=(2\pi^2/9D)I_0^2(\Gamma/3D)$.
\paragraph{$q$-state gate.}
Same clock as the phase model, $\sin3\theta\to\sin q\theta$, drive $K\,\mathrm{Im}[S_qe^{-i\theta}]$ with $S_q$ as in Sec.~\ref{sec:zq}; output read as the nearest of the $q$ wells; 100 trials for each of the $q^2$ input pairs.
\paragraph{Phase model.}
Eq.~\eqref{eq:phase} is integrated by Euler--Maruyama with $dt=0.01$ (units $\Gamma^{-1}$). Clock: inputs on at $t=0$; pump $\Gamma(t)$ ramped linearly from $0$ over $t\in[8,18]$; inputs released at $t=22$; relaxation to $t=30$. Output read as the nearest well. Each truth-table entry uses 60--200 random initial phases.
\paragraph{Slow-flow model.}
$g=3$, $\kappa=\mu=1$, $\epsilon=0.5$, $K=1$, $D_A=0.01$, same clock envelope applied to $g$ and $\epsilon$.
\paragraph{Time-domain model.}
$\mu_0=0.15$, $\epsilon_0=0.05$ (with a saturation factor $1/(1+(x/1.5)^4)$ on the pump term to avoid the parametric instability), $F=0.03$, $dt=0.01$; pre-hold to $t=80$, pump ramp over $[80,230]$, inputs released at $t=300$, relaxation to $t=450$; after the relaxation stage the integration is continued for a further 30 oscillator periods with the pump on and no input, and the phase is read by projecting $x(t)$ on $e^{-it}$ over that window, i.e.\ entirely after input release. The equation is integrated as a first-order system with the semi-implicit Euler scheme (velocity, then position) at $dt=0.01$, i.e.\ 628 steps per oscillator period; during the pre-hold the oscillator is damped ($\mu=-0.10$) so that it follows the forcing, and $\mu$ and $\epsilon$ are then ramped together to their operating values; the calibration run uses one input at forcing phase $0^\circ$ and $\alpha=0$, and all logical phases are the readout phase minus the calibrated reference, reduced to the nearest of $0^\circ$, $120^\circ$, $240^\circ$. In the slow-flow model the complex noise is $\sqrt{2D_A\,dt}\,(\xi_1+i\xi_2)$ with $\xi_{1,2}$ independent unit normals.
\paragraph{Use of AI tools in the research.} Generative AI tools assisted in drafting and debugging the synthesis and simulation scripts listed below and in checking derivations; every script was run, and every result reported here was produced and verified, by the author.
\paragraph{Code and data availability.} All synthesis and simulation scripts (closure and minimum-tree search, majority comparison, phase, amplitude--phase and time-domain gate models, cascade, first-passage, network and $q$-state simulations) and the data behind every figure and table are provided as Supplemental Material~\cite{sm} and will be deposited in a public repository with a persistent identifier at publication.

\appendix
\section{Gate expressions}\label{app:expr}
Exact minimum-size expression trees from the size search of Sec.~\ref{sec:methods}, with $\rps$ abbreviated as $g$, $\bar\rps$ as $\bar g$, and $(x{+}k)$ denoting a fixed phase shift; gate counts in parentheses. Several minima are degenerate; one representative is given. With $g$ and constants only:
{\small
\begin{align*}
x+1 &= g(g(0,x),g(1,g(x,2))) &(4)\\
x+2 &= g(g(0,g(1,g(x,2))),g(1,g(2,g(0,g(1,x))))) &(8)\\
-x &= g(g(0,x),g(1,g(2,g(0,g(1,x))))) &(6)\\
\max(x,y) &= g(g(0,g(1,g(2,g(0,g(y,g(1,x)))))),g(1,g(2,g(0,g(1,g(2,g(0,g(y,x)))))))) &(14)\\
\min(x,y) &= g(g(2,g(0,g(1,g(2,g(y,g(0,x)))))),g(0,g(1,g(2,g(0,g(1,g(y,g(x,2)))))))) &(14)\\
\text{sum}\;(x+y)\bmod3 &= g(L,R),\quad L=g(g(0,x),g(1,g(2,g(y,g(g(1,y),g(x,2)))))), &(19)\\ &\qquad\qquad\;\; R=g(g(1,g(y,g(x,g(0,y)))),g(2,g(0,g(1,g(2,g(y,x))))))\\
\text{carry}\;[x+y\ge3] &= g(0,g(1,g(2,g(0,g(1,g(y,x)))))) &(6)\\
[x=y] &= g(0,g(1,g(g(1,y),g(g(1,x),g(g(1,y),g(2,g(0,g(y,g(x,g(y,2)))))))))) &(13)\\
[x\succ y] &= g(0,g(g(0,y),g(g(0,g(1,x)),g(2,g(y,g(g(1,y),g(x,2))))))) &(11)\\
\end{align*}
With $g$, $\bar g$ and constants:
\begin{align*}
x+1 &= g(g(0,x),g(1,g(x,2))) &(4)\\
x+2 &= \bar g(\bar g(1,x),\bar g(0,\bar g(x,2))) &(4)\\
-x &= g(\bar g(1,x),g(2,g(0,x))) &(4)\\
\max(x,y) &= g(\bar g(y,x),\bar g(2,g(y,x))) &(4)\\
\min(x,y) &= \bar g(g(y,x),g(0,\bar g(y,x))) &(4)\\
\text{sum}\;(x+y)\bmod3 &= g(L,R),\quad L=g(0,g(g(y,x),\bar g(1,\bar g(y,x)))), &(13)\\ &\qquad\qquad\;\; R=\bar g(\bar g(\bar g(1,y),\bar g(0,x)),g(2,\bar g(y,g(0,x))))\\
\text{carry}\;[x+y\ge3] &= \bar g(1,\bar g(0,g(y,x))) &(3)\\
[x=y] &= g(0,\bar g(g(\bar g(0,y),g(1,x)),\bar g(\bar g(1,x),\bar g(g(0,y),\bar g(x,2))))) &(10)\\
[x\succ y] &= g(0,g(g(g(0,x),g(y,2)),\bar g(\bar g(y,x),g(1,x)))) &(8)\\
\end{align*}
With $g$, constants and free shifts:
\begin{align*}
-x &= g(g(0,x),g((x{+}1),g((x{+}2),1))) &(4)\\
\max(x,y) &= g(g((x{+}2),g(0,(y{+}2))),g(1,g(2,g((y{+}2),(x{+}2))))) &(6)\\
\min(x,y) &= g(g(0,g((y{+}2),(x{+}2))),g((y{+}2),g((x{+}2),y))) &(5)\\
\text{sum}\;(x+y)\bmod3 &= g(L,R),\quad L=g(0,g(g((x{+}1),(y{+}2)),g((x{+}2),g(y,x)))), &(12)\\ &\qquad\qquad\;\; R=g(1,g(2,g(g((x{+}1),(y{+}1)),g((y{+}2),g((x{+}2),y)))))\\
\text{carry}\;[x+y\ge3] &= g(0,g((y{+}2),(x{+}2))) &(2)\\
[x=y] &= g(0,g(g(0,g((x{+}1),(y{+}2))),g(g(0,(x{+}1)),g(y,g((x{+}2),2))))) &(8)\\
[x\succ y] &= g(0,g(g(0,g((x{+}1),y)),g(g(0,(x{+}1)),g((y{+}1),g((x{+}2),2))))) &(8)\\
\end{align*}
With $g$, $\bar g$, constants and free shifts:
\begin{align*}
-x &= g(g(0,x),\bar g((x{+}2),2)) &(3)\\
\max(x,y) &= g(\bar g(y,x),\bar g(2,g(y,x))) &(4)\\
\min(x,y) &= g(\bar g(y,x),g(0,g((y{+}2),(x{+}2)))) &(4)\\
\text{sum}\;(x+y)\bmod3 &= g(g(0,g(g((x{+}1),(y{+}2)),\bar g((y{+}1),x))),\bar g(2,g(g((x{+}1),y),\bar g((y{+}2),x)))) &(9)\\
\text{carry}\;[x+y\ge3] &= g(0,g((y{+}2),(x{+}2))) &(2)\\
[x=y] &= g(0,g(g((x{+}1),g(0,(y{+}2))),g(\bar g(0,(x{+}2)),\bar g((x{+}1),y)))) &(7)\\
[x\succ y] &= g(0,g(g((x{+}1),g(0,y)),g(\bar g(0,(x{+}2)),\bar g((x{+}1),(y{+}1))))) &(7)\\
\end{align*}
}
The 15-gate half-adder simulated in Secs.~\ref{sec:circuits} and \ref{sec:network} uses the depth-minimal expressions $\text{carry}=g(0,g((x{+}2),(y{+}2)))$ and $\text{sum}=g(L,R)$ with $L=g(g(0,g(x,(y{+}2))),\,g(g(1,(x{+}2)),g(y,2)))$, $R=g(g(1,g((x{+}1),(y{+}2))),\,g(g(2,(y{+}1)),g(0,(x{+}2))))$ (13 gates, depth 4).
\section{Raw readout phases of the time-domain model}\label{app:raw}
\begin{figure}[htb]\centering
\includegraphics[width=0.7\textwidth]{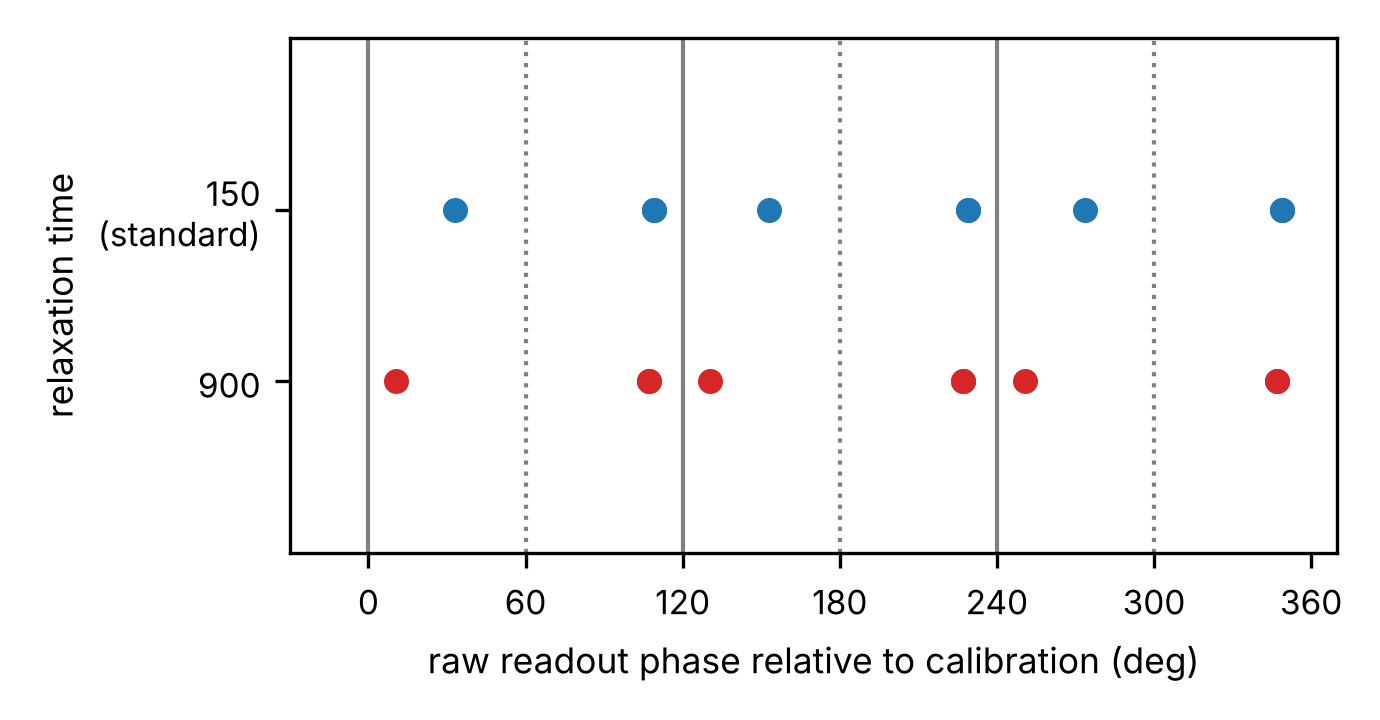}
\caption{Unquantized readout phases of the time-domain model for all nine inputs at $\alpha=30^\circ$ (solid lines: wells; dotted lines: separatrices).}
\label{fig:s1raw}
\end{figure}

Figure~\ref{fig:s1raw} shows the unquantized readout phase $\arg\int x(t)e^{-it}dt$ of the van der Pol model of Sec.~\ref{sec:numerics} for all nine inputs at $\alpha=30^\circ$, relative to a single calibration run (one input at $0^\circ$, $\alpha=0$, relaxation window 900), for the standard relaxation window of 150 time units and for a sixfold longer window. Several data points overlap because different input pairs yield identical or nearly identical readout phases. All readouts lie inside the correct $\pm60^\circ$ basin; the residual offset from the well centre ($\le34^\circ$, shrinking to $\le13^\circ$ with the longer window) reflects the slow phase relaxation of the weakly, saturably pumped oscillator (effective restoring rate $\sim0.01$) within the simulation window.
\section*{Competing interests}
Y.-K.K. is the inventor on Korean patent applications 10-2026-0255659 (filed 9 December 2026) and 10-2026-0265939 (filed 18 December 2026), both by Kyung Hee University Industry--Academic Cooperation Foundation, which cover the logic device, operating method and circuits described here.
\section*{AI use disclosure}
Generative AI tools (OpenAI ChatGPT and Anthropic Claude) were used to assist with literature cross-checking, the exploration of theoretical arguments and analytical derivations, the development and debugging of the simulation and synthesis codes, and critical revision of the manuscript. The author independently reviewed and verified the mathematical arguments, numerical implementations, results and conclusions, and takes full responsibility for the content.

\end{document}